\documentclass[aip,jcp,reprint,longbibliography,nofootinbib,floatfix]{revtex4-2}
\usepackage[T1]{fontenc}
\usepackage{amsmath,amssymb,bm,booktabs,microtype,graphicx}
\usepackage[dvipsnames]{xcolor}
\usepackage{hyperref}
\hypersetup{colorlinks=true,linkcolor=MidnightBlue,citecolor=MidnightBlue,urlcolor=MidnightBlue}
\newcommand{\Ha}{\mathrm{Ha}}
\newcommand{\uHa}{\mu\mathrm{Ha}}

\usepackage{pgfplots}
\pgfplotsset{compat=1.18}
\definecolor{lake}{RGB}{0,95,120}
\definecolor{rust}{RGB}{173,65,19}
\begin{document}
\title{On-site pair corrections for atoms and molecules in gausslet bases}
\author{Steven R. White}
\email{srwhite@uci.edu}
\affiliation{Department of Physics and Astronomy, University of California, Irvine, California 92697, USA}
\date{December 29, 2026}
\begin{abstract}
The basis set dependence of the correlation energy of an atom
is remarkably well reproduced by correlating just two electrons
at a time. In the independent electron pair approximation (IEPA)
each pair moves in the frozen Hartree--Fock field of the other
electrons. We can thus calculate the pair energies in very large
bases and extrapolate them to the complete basis set limit.
In a small basis of gausslets, orthonormal orbitals localized
in real space, we reduce the repulsion between two electrons
on the same gausslet. We fit this on-site pair correction to
reproduce selected sums of pair energies and then correlate all
the electrons with the modified Hamiltonian.
For every atom from Li through Ne, about 200 functions with the
correction give a more accurate total energy than about 850
without it. In the larger bases the corrected energies agree
with reference calculations to a few parts in $10^7$.
Simply adding the missing IEPA energy works about as well for
atomic total energies. Changing the interaction also allows the
wavefunction to adjust, which can be important in a molecule.
For LiH at its equilibrium bond length, fitting to the energies
of the core and bond pairs gives binding energies within 20 microhartrees of the reference
value in three successive bases. We also test a simpler
approximation using only atomic pair energies.
\end{abstract}
\maketitle

\section{Introduction}
Most calculations of atomic and molecular energies begin with a finite
basis of one-electron orbitals. Antisymmetrized products of these
orbitals span the space in which we determine the many-electron
wavefunction. Even for helium, the energy converges slowly as we
enlarge the orbital basis. The difficulty is the electron--electron
cusp, a kink in the wavefunction at the point where two electrons
meet. Since they can meet anywhere in the atom, we need high spatial
resolution throughout the atom to describe the cusp with products of
smooth one-electron orbitals.

Treating the cusp explicitly can reduce the size of the basis
but often complicates the calculation. The explicitly
correlated R12 and F12 methods introduce integrals involving functions
of the interelectronic distance.\cite{Kutzelnigg1985R12,TenNo2004Slater}
A pairwise Jastrow factor can be incorporated through transcorrelation,
which generally gives a non-Hermitian Hamiltonian with induced
three-electron terms.\cite{BoysHandy1969TC,Cohen2019Jastrow,Haupt2023Jastrow,Dobrautz2024TC}
Canonical transformations can fold the effects of high-energy functions,
such as fine-scale wavelets, into an effective Hamiltonian.\cite{White2002CanonicalTransformation,WatsonChan2016MinimalBasis}

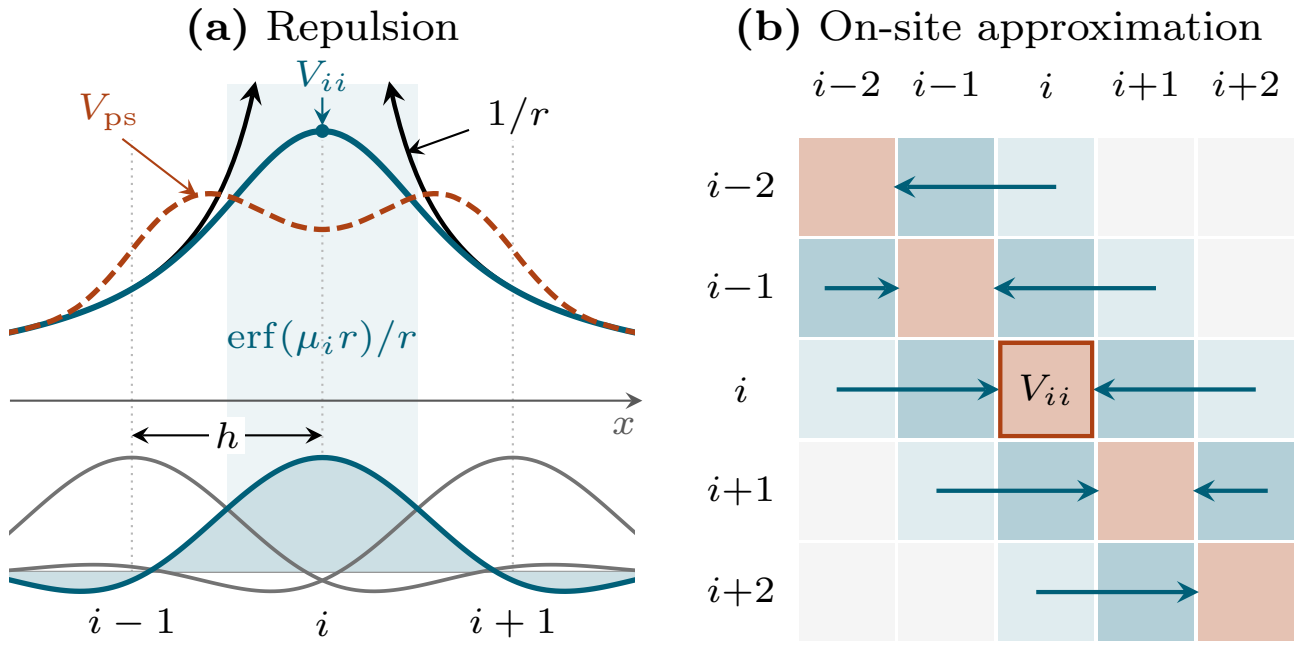
\begin{figure}[!t]
\centering
\begin{tikzpicture}[x=1.26cm,y=.74cm,font=\scriptsize,>=stealth,inner sep=1pt]
\def\gten{plot[smooth] coordinates {
(-4.6000,0.00099)(-4.5500,0.00156)(-4.5000,0.00213)(-4.4500,0.00270)
(-4.4000,0.00323)(-4.3500,0.00372)(-4.3000,0.00416)(-4.2500,0.00455)
(-4.2000,0.00490)(-4.1500,0.00520)(-4.1000,0.00544)(-4.0500,0.00559)
(-4.0000,0.00564)(-3.9500,0.00551)(-3.9000,0.00517)(-3.8500,0.00454)
(-3.8000,0.00358)(-3.7500,0.00226)(-3.7000,0.00055)(-3.6500,-0.00152)
(-3.6000,-0.00390)(-3.5500,-0.00650)(-3.5000,-0.00921)(-3.4500,-0.01192)
(-3.4000,-0.01450)(-3.3500,-0.01683)(-3.3000,-0.01881)(-3.2500,-0.02036)
(-3.2000,-0.02140)(-3.1500,-0.02189)(-3.1000,-0.02180)(-3.0500,-0.02106)
(-3.0000,-0.01965)(-2.9500,-0.01749)(-2.9000,-0.01453)(-2.8500,-0.01070)
(-2.8000,-0.00597)(-2.7500,-0.00033)(-2.7000,0.00618)(-2.6500,0.01347)
(-2.6000,0.02136)(-2.5500,0.02962)(-2.5000,0.03793)(-2.4500,0.04596)
(-2.4000,0.05332)(-2.3500,0.05962)(-2.3000,0.06449)(-2.2500,0.06758)
(-2.2000,0.06860)(-2.1500,0.06733)(-2.1000,0.06358)(-2.0500,0.05727)
(-2.0000,0.04837)(-1.9500,0.03691)(-1.9000,0.02303)(-1.8500,0.00689)
(-1.8000,-0.01123)(-1.7500,-0.03099)(-1.7000,-0.05197)(-1.6500,-0.07366)
(-1.6000,-0.09547)(-1.5500,-0.11672)(-1.5000,-0.13665)(-1.4500,-0.15444)
(-1.4000,-0.16922)(-1.3500,-0.18011)(-1.3000,-0.18622)(-1.2500,-0.18671)
(-1.2000,-0.18080)(-1.1500,-0.16785)(-1.1000,-0.14736)(-1.0500,-0.11898)
(-1.0000,-0.08261)(-0.9500,-0.03832)(-0.9000,0.01356)(-0.8500,0.07252)
(-0.8000,0.13785)(-0.7500,0.20867)(-0.7000,0.28397)(-0.6500,0.36262)
(-0.6000,0.44340)(-0.5500,0.52504)(-0.5000,0.60620)(-0.4500,0.68551)
(-0.4000,0.76158)(-0.3500,0.83302)(-0.3000,0.89844)(-0.2500,0.95651)
(-0.2000,1.00598)(-0.1500,1.04575)(-0.1000,1.07486)(-0.0500,1.09263)
(0.0000,1.09860)(0.0500,1.09263)(0.1000,1.07486)(0.1500,1.04575)
(0.2000,1.00598)(0.2500,0.95651)(0.3000,0.89844)(0.3500,0.83302)
(0.4000,0.76158)(0.4500,0.68551)(0.5000,0.60620)(0.5500,0.52504)
(0.6000,0.44340)(0.6500,0.36262)(0.7000,0.28397)(0.7500,0.20867)
(0.8000,0.13785)(0.8500,0.07252)(0.9000,0.01356)(0.9500,-0.03832)
(1.0000,-0.08261)(1.0500,-0.11898)(1.1000,-0.14736)(1.1500,-0.16785)
(1.2000,-0.18080)(1.2500,-0.18671)(1.3000,-0.18622)(1.3500,-0.18011)
(1.4000,-0.16922)(1.4500,-0.15444)(1.5000,-0.13665)(1.5500,-0.11672)
(1.6000,-0.09547)(1.6500,-0.07366)(1.7000,-0.05197)(1.7500,-0.03099)
(1.8000,-0.01123)(1.8500,0.00689)(1.9000,0.02303)(1.9500,0.03691)
(2.0000,0.04837)(2.0500,0.05727)(2.1000,0.06358)(2.1500,0.06733)
(2.2000,0.06860)(2.2500,0.06758)(2.3000,0.06449)(2.3500,0.05962)
(2.4000,0.05332)(2.4500,0.04596)(2.5000,0.03793)(2.5500,0.02962)
(2.6000,0.02136)(2.6500,0.01347)(2.7000,0.00618)(2.7500,-0.00033)
(2.8000,-0.00597)(2.8500,-0.01070)(2.9000,-0.01453)(2.9500,-0.01749)
(3.0000,-0.01965)(3.0500,-0.02106)(3.1000,-0.02180)(3.1500,-0.02189)
(3.2000,-0.02140)(3.2500,-0.02036)(3.3000,-0.01881)(3.3500,-0.01683)
(3.4000,-0.01450)(3.4500,-0.01192)(3.5000,-0.00921)(3.5500,-0.00650)
(3.6000,-0.00390)(3.6500,-0.00152)(3.7000,0.00055)(3.7500,0.00226)
(3.8000,0.00358)(3.8500,0.00454)(3.9000,0.00517)(3.9500,0.00551)
(4.0000,0.00564)(4.0500,0.00559)(4.1000,0.00544)(4.1500,0.00520)
(4.2000,0.00490)(4.2500,0.00455)(4.3000,0.00416)(4.3500,0.00372)
(4.4000,0.00323)(4.4500,0.00270)(4.5000,0.00213)(4.5500,0.00156)
(4.6000,0.00099)}}
\def\soft{plot[smooth] coordinates {
(0.0000,2.41048)(0.0500,2.40135)(0.1000,2.37431)(0.1500,2.33046)
(0.2000,2.27151)(0.2500,2.19966)(0.3000,2.11746)(0.3500,2.02761)
(0.4000,1.93280)(0.4500,1.83558)(0.5000,1.73819)(0.5500,1.64256)
(0.6000,1.55019)(0.6500,1.46221)(0.7000,1.37936)(0.7500,1.30205)
(0.8000,1.23043)(0.8500,1.16443)(0.9000,1.10384)(0.9500,1.04831)
(1.0000,0.99748)(1.0500,0.95094)(1.1000,0.90828)(1.1500,0.86912)
(1.2000,0.83309)(1.2500,0.79987)(1.3000,0.76916)(1.3500,0.74071)
(1.4000,0.71427)(1.4500,0.68965)(1.5000,0.66666)(1.5500,0.64516)
(1.6000,0.62500)(1.6500,0.60606)(1.7000,0.58824)(1.7500,0.57143)
(1.8000,0.55556)(1.8500,0.54054)(1.9000,0.52632)(1.9500,0.51282)
(2.0000,0.50000)(2.0500,0.48780)(2.1000,0.47619)(2.1500,0.46512)
(2.2000,0.45455)(2.2500,0.44444)(2.3000,0.43478)(2.3500,0.42553)
(2.4000,0.41667)(2.4500,0.40816)(2.5000,0.40000)(2.5500,0.39216)
(2.6000,0.38462)}}
\def\pseudo{plot[smooth] coordinates {
(-2.5200,0.39683)(-2.4000,0.41667)
(-2.2000,0.45455)(-2.0000,0.50000)(-1.8750,0.54700)(-1.8000,0.56600)
(-1.7250,0.58600)(-1.6500,0.60800)(-1.5750,0.63400)(-1.5000,0.67000)
(-1.4250,0.71000)(-1.3500,0.77000)(-1.2750,0.85000)(-1.2000,0.96000)
(-1.1250,1.09000)(-1.0500,1.24000)(-0.9750,1.40000)(-0.9000,1.55000)
(-0.8250,1.68000)(-0.7500,1.77000)(-0.6750,1.83000)(-0.6000,1.85000)
(-0.5250,1.84000)(-0.4500,1.80000)(-0.3750,1.74000)(-0.3000,1.68000)
(-0.2250,1.62000)(-0.1500,1.57000)(-0.0750,1.54000)(0.0000,1.53000)
(0.0750,1.54000)(0.1500,1.57000)(0.2250,1.62000)(0.3000,1.68000)
(0.3750,1.74000)(0.4500,1.80000)(0.5250,1.84000)(0.6000,1.85000)
(0.6750,1.83000)(0.7500,1.77000)(0.8250,1.68000)(0.9000,1.55000)
(0.9750,1.40000)(1.0500,1.24000)(1.1250,1.09000)(1.2000,0.96000)
(1.2750,0.85000)(1.3500,0.77000)(1.4250,0.71000)(1.5000,0.67000)
(1.5750,0.63400)(1.6500,0.60800)(1.7250,0.58600)(1.8000,0.56600)
(1.8750,0.54700)(2.0000,0.50000)(2.2000,0.45455)(2.4000,0.41667)
(2.5200,0.39683)}}
\fill[lake!7] (-.5,-1.53) rectangle (.5,2.83);
\foreach \s in {-1,0,1}{
 \draw[black!28,densely dotted] (\s,-1.53) -- (\s,2.33);}
\node[font=\footnotesize] at (0,3.32) {\textbf{(a)} Repulsion};
\draw[black!65,->] (-1.64,0)--(1.68,0) node[below left,yshift=-2pt] {$x$};
\begin{scope}
\clip (-1.64,0) rectangle (1.64,2.98);
\foreach \s in {-1,1}{
 \begin{scope}[xscale=\s]
 \draw[black,line width=.85pt,->] plot[domain=2.52:.35,samples=76] (\x,{1/\x});
 \draw[lake,line width=1.15pt] \soft;
 \end{scope}}
\draw[rust,line width=1pt,dash pattern=on 3pt off 1.35pt] \pseudo;
\end{scope}
\node[rust] at (-1.12,2.58) {$V_{\rm ps}$};
\draw[rust,->] (-1.05,2.34)--(-.66,1.83);
\node at (1.03,2.55) {$1/r$};
\draw[->] (.77,2.42)--(.443,2.22);
\node[lake] at (0,.55) {$\mathrm{erf}(\mu_i r)/r$};
\fill[lake] (0,2.41048) circle (1.3pt);
\draw[lake,<-] (0,2.46)--(0,2.71) node[above] {$V_{ii}$};
\draw[<->] (-1,-.31)--(0,-.31) node[midway,fill=white] {$h$};
\begin{scope}[shift={(0,-1.53)},yscale=.93]
 \clip (-1.64,-.32) rectangle (1.64,1.15);
 \draw[black!45] (-1.64,0)--(1.64,0);
 \fill[lake!20] \gten -- cycle;
 \foreach \s in {-1,1}{
  \begin{scope}[xshift=\s*1.26cm]
  \draw[black!55,line width=.7pt] \gten;
  \end{scope}}
 \draw[lake,line width=1pt] \gten;
\end{scope}
\foreach \s/\idx in {-1/i-1,0/i,1/i+1}
 \node at (\s,-1.99) {$\idx$};
\node[font=\footnotesize] at (3.55,3.32) {\textbf{(b)} On-site approximation};
\begin{scope}[shift={(3.8,.10)},x=.66cm,y=.67cm]
 \foreach \a in {-2,-1,0,1,2}{
  \foreach \b in {-2,-1,0,1,2}{
   \pgfmathtruncatemacro{\dist}{abs(\a-\b)}
   \edef\shadecell{\ifcase\dist rust!32\or lake!30\or lake!12\else black!4\fi}
   \fill[\shadecell] (\b-.48,-\a-.48) rectangle (\b+.48,-\a+.48);}}
 \foreach \s/\idx in {-2/i{-}2,-1/i{-}1,0/i,1/i{+}1,2/i{+}2}{
  \node at (\s,3) {$\idx$};
  \node at (-3.06,-\s) {$\idx$};
  \ifnum\s>-2
   \draw[lake,->,thick] ({max(-2.22,\s-2.1)},-\s)--(\s-.47,-\s);
  \fi
  \ifnum\s<2
   \draw[lake,->,thick] ({min(2.22,\s+2.1)},-\s)--(\s+.47,-\s);
  \fi}
 \draw[rust,thick] (-.46,-.46) rectangle (.46,.46);
 \node at (0,0) {$V_{ii}$};
\end{scope}
\end{tikzpicture}
\caption{\label{fig:smoothing}(a) The Coulomb repulsion $1/r$
(black) between two electrons a distance $r=|x|$ apart, and two
smoother potentials that could replace it in a finite basis. One-dimensional
gausslets with spacing $h$ are shown below. The blue curve is
$\operatorname{erf}(\mu_i r)/r$, with $\mu_i$ chosen so that its
value at $r=0$ equals $V_{ii}$, the repulsion between two electrons
on the same gausslet $i$. For a cubic lattice of the G10 gausslets
of Sec.~\ref{sec:basis} this gives $\mu_i h=2.136$. The dashed curve
is a pseudopotential $V_{\rm ps}$ (schematic, after Fig.~1 of
Ref.~\onlinecite{Fahy}), which exceeds $1/r$ near the neighboring
gausslets. (b) Part of the interaction matrix $V_{ij}$, the repulsion
between an electron on gausslet $i$ and one on gausslet $j$. Smoothing
the Coulomb interaction would change not only the on-site repulsions
$V_{ii}$ (orange) but also the elements for first and second neighbors
(dark and light blue). We change only the $V_{ii}$. Fitting them to
pair energies makes up for the changes we leave out on the neighbors,
as the arrows indicate. Thus the correction acts only when
two opposite-spin electrons occupy the same gausslet.}
\end{figure}

Our starting point was the idea of an electron--electron
pseudopotential.\cite{LloydWilliamsNeedsConduit2015ElectronPseudopotential,Fahy}
Suppose we could smooth the Coulomb repulsion at short distances
while preserving the energy of a pair of electrons
[Fig.~\ref{fig:smoothing}(a)]. The wavefunction would then be
smoother as well, and easier to represent in a small orbital
basis. As we enlarge the basis we can describe the motion of the
two electrons at progressively smaller separations, so we should
be able to reduce the range of the smoothing, recovering the
Coulomb interaction in the complete-basis limit.

We can use the same idea without ever constructing a
pseudopotential. A finite basis already describes how electrons
avoid one another at larger separations. We need to correct only for
the short-range correlation that the particular basis we are using
cannot describe. Two recent approaches make such a correction
locally. Hapka and coauthors added a short-range
two-electron interaction to the Hamiltonian used
to calculate the correlation energy.\cite{Hapka2025Dressed}
Scemama and Savin derived an energy correction from the
probability density for two electrons to coincide and a local
length scale set by the basis.\cite{ScemamaSavin2026Cusp}
Both use the smooth potential $\operatorname{erf}(\mu r)/r$ of
Fig.~\ref{fig:smoothing}(a) to model the local resolution of the
basis.

Gausslets are well suited to a local correction. They are smooth
orthonormal functions, each localized around its own point in
space.\cite{White17} In a basis of delocalized orbitals, even an
interaction that acts only when two electrons coincide can
scatter them from one pair of orbitals into many others, since
all four orbitals need only overlap somewhere. With gausslets
only a few functions have appreciable amplitude where
two electrons meet. This leaves a small number of local terms to
consider in correcting the cusp.\cite{White17,QiuWhite2021}
The simplest is the double occupancy $n_{i\uparrow}n_{i\downarrow}$,
which is one when two electrons occupy gausslet $i$ and zero
otherwise. Qiu and White used the double occupancies to estimate
the missing energy, with the same two parameters for every
system, and added it at the end of the calculation.\cite{QiuWhite2021}

Here we change the interaction itself, so that the wavefunction
can respond. In a gausslet basis we can accurately approximate
the Coulomb interaction by a sum of density--density terms
(the diagonal approximation).
Of the repulsions $V_{ij}$ between electrons on gausslets $i$
and $j$, we change only the on-site terms $V_{ii}$
[Fig.~\ref{fig:smoothing}(b)].

Even a simple treatment of the cusp can recover most of the missing
energy. In helium, for example, multiplying a product of two $1s$
orbitals by $1+r_{12}/2$ recovers over 80\% of the energy missing
from the orbital product.\cite{Kutzelnigg1985R12} This factor gives
the wavefunction the correct slope where the electrons meet, which is
all that the cusp condition fixes. The energy also depends on
how the two electrons adjust over the whole region left unresolved by
the basis. To get well below a millihartree we have to
account for this adjustment as well.

Here we show that changing only the on-site repulsions can give
energies within a few microhartrees of the complete basis set (CBS)
limit for light atoms. The essential ingredient is a set of accurate
pair energies specific to each atom. We obtain them from the
independent electron pair approximation
(IEPA).\cite{Kutzelnigg1977Pair} In IEPA we correlate
two electrons at a time while the others remain frozen in their
Hartree--Fock orbitals. The resulting change in the energy is the
pair energy. Adding the pair energies for all pairs to the
Hartree--Fock energy gives the IEPA energy.

The electron--electron cusp, absent in Hartree--Fock theory,
is already fully present in the two-electron problem we solve
in IEPA. When two electrons come within a gausslet width of
one another, it is unlikely that a third electron will be
in the same small region. We thus expect correlations involving
three or more electrons to be less sensitive to the local
resolution of the basis. IEPA may then reproduce much of the
basis dependence of full configuration interaction (FCI), the exact
solution in a given basis, even when the IEPA and FCI energies
themselves differ considerably. The diagonal approximation makes
IEPA in a gausslet basis efficient enough to obtain essentially
exact pair energies in bases far too large for FCI on the whole atom.
We use the change in the pair energies on enlarging the basis
to correct the interaction in the small basis. We call this
method the \emph{on-site pair correction} (OSPC).

Consider boron. In the CBS limit the IEPA energy is about
$14\,\mathrm{mHa}$ below the exact energy. In our smallest basis,
with 209 functions, the estimated FCI energy is about
$3\,\mathrm{mHa}$ too high. Yet using the IEPA pair energies to
correct the interaction in this same basis reduces the error by
about two orders of magnitude, to $+31\,\uHa$. With 869 functions
the correction reduces the estimated FCI error from $+390\,\uHa$
to about 3--5\,$\uHa$.

We could also leave the interaction unchanged and add the difference
between the CBS and finite-basis IEPA energies to the five-electron
energy. In the 209-function basis this \emph{additive correction}
gives an error of $-27\,\uHa$. We prefer to correct the Hamiltonian
so that the wavefunction can respond. But the success of the
additive correction suggests that for
an atomic total energy what matters most is the sum of the pair energies.
We would still like to get the individual pairs right.
In a molecule, for example, an error in a core pair might
compensate for an error in a bond pair at one internuclear
distance and fail to do so at another.

Section~\ref{sec:basis} describes the bases and the starting
Hamiltonian. In Secs.~\ref{sec:operator} and \ref{sec:pairs}
we estimate how the correction varies from site to site and
fit it to IEPA pair energies. In Sec.~\ref{sec:remainder} we
examine the correlation beyond IEPA and the difference between
correcting the interaction and correcting the energy.
Sections~\ref{sec:atoms} and \ref{sec:molecules} give results
for the first-row atoms, LiH and Be$_2$. We discuss applications
to larger molecules in Sec.~\ref{sec:discussion}.

\section{The basis and the uncorrected Hamiltonian}
\label{sec:basis}
Gausslets are smooth, localized, orthonormal combinations of
Gaussians.\cite{White17} We use the G10 gausslets, which have
tenth-order polynomial completeness. Each gausslet is centered
at its own point in space, so we often refer to a gausslet as
a \emph{site} and to the set of gausslets as a \emph{lattice}.
We use two different constructions in three dimensions.

For atoms we combine radial gausslets\cite{White2026RadialGausslets}
with angular gausslets.\cite{White2026AngularGausslets} Each radial
gausslet defines a shell around the nucleus, and each shell carries
$N_{\rm sph}$ angular gausslets. We name an atomic basis by its values
of $N_{\rm sph}$. In our smallest bases there are 12 angular gausslets
on every shell. In some cases we vary $N_{\rm sph}$
with the radius, and a notation such as 12/24/12 indicates
12 per shell in the core, 24 in the valence region and 12 in the tail.
Our largest atomic bases have 12 per shell near the nucleus, then 32,
then 72 in the valence region and 32 again in the tail. We denote them
12/32/72, leaving the tail out of the name.

For molecules we use Cartesian gausslets in nested shells,\cite{WhiteLindsey2023,WhitePQS2026}
with $q$ gausslets along each edge of a cubic shell. A larger $q$
gives a larger and more accurate basis.

To improve the occupied orbitals we supplement the gausslets
with a few additional functions.\cite{QiuWhite2021} For atoms
these are radial Hartree--Fock orbitals from a finer basis,
combined with spherical harmonics. For molecules we use
contracted Gaussians. We project out the gausslet components
of each additional function and
orthonormalize what remains. We include these \emph{residual
functions}, or \emph{residual Gaussians} in molecules, in the
basis size $N$ (Appendix~\ref{app:bases}). Only our smallest Ne
basis, from Ref.~\onlinecite{White2026GaussletSolvers}, has none.

The essential property of gausslets is that they integrate
smooth functions as if each were a weighted delta function.
This property lets us approximate the four-index electron--electron
interaction tensor by a two-index matrix $V_{ij}$, the repulsion
between an electron on site $i$ and one on site $j$. In this
integral diagonal approximation\cite{White19,WhiteLindsey2023}
an electron on gausslet $\varphi_i$ is represented by
$\varphi_i/w_i$ rather than by its density $\varphi_i^2$, where
$w_i=\int\varphi_i(\mathbf r)\,d^3r$. Thus
\begin{equation}
 V_{ij}=\frac{1}{w_iw_j}\int\!\!\int
 \frac{\varphi_i(\mathbf r)\varphi_j(\mathbf r')}
 {|\mathbf r-\mathbf r'|}\,d^3r\,d^3r' .
 \label{eq:vij}
\end{equation}
In atoms we make the same approximation separately for the radial
and the angular gausslets.\cite{White2026RadialGausslets,White2026AngularGausslets}
The interaction is
\begin{equation}
 \hat V=\sum_i V_{ii}n_{i\uparrow}n_{i\downarrow}
       +\sum_{i<j}V_{ij}n_i n_j ,
 \label{eq:interaction}
\end{equation}
where $n_{i\uparrow}$ and $n_{i\downarrow}$ are the up- and
down-spin occupations of site $i$ and
$n_i=n_{i\uparrow}+n_{i\downarrow}$. We change only the first
sum, which acts on doubly occupied sites.

In every basis we first make the Hartree--Fock (HF) energy
equal to its complete-basis value for the chosen state.
This requires a one-electron operator $\hat X$ and a constant
$C_{\rm HF}$ (Ref.~\onlinecite{White2026Screening} and
Appendix~\ref{app:reference}). Both are included in our
starting Hamiltonian $\hat H_0$. Throughout the paper
\emph{uncorrected} refers only to the two-electron interaction.

\section{The spatial dependence of the on-site pair correction}
\label{sec:operator}
The repulsion $V_{ii}$ of two electrons on the same gausslet
is finite even though $1/r$ diverges when the electrons meet.
What the basis lacks is the freedom for the electrons to avoid
one another \emph{within} the gausslet. To allow for the energy
they would gain by doing so, we add
\begin{equation}
 \hat W=\sum_{i\in{\cal G}}d_i n_{i\uparrow}n_{i\downarrow}
 \label{eq:onsite}
\end{equation}
to $\hat H_0$, with $d_i$ negative. The set $\mathcal G$ includes
all the gausslets but none of the residual functions. In effect
we specify just one matrix element of an electron--electron
pseudopotential at each site.

In an atom the gausslets near the nucleus are much smaller than
those in the tail. How much should we reduce $V_{ii}$ on a small
gausslet compared with a large one?

To understand the physics, we first model a gausslet as a
constant $h^{-3/2}$ over a cube of side $h$. The repulsion
$V_{ii}$ already included in $\hat H_0$ is the average of
$1/r_{12}$ over the two electron positions in the cube, and
thus varies as $1/h$.

Now allow excitations to higher orbitals of the cube.
For a double excitation $\nu$ the Coulomb matrix element
is $A_\nu/h$ and the kinetic energy cost is $B_\nu/h^2$, with
$A_\nu$ and $B_\nu$ independent of $h$. For small $h$ we can
thus treat the repulsion perturbatively. The double excitations
give a second-order correlation energy
\begin{equation}
 E_{\rm corr}^{(2)}=-\sum_\nu\frac{|A_\nu/h|^2}{B_\nu/h^2}
                   =-\sum_\nu\frac{|A_\nu|^2}{B_\nu},
 \label{eq:cube-energy}
\end{equation}
which is \emph{independent} of $h$.
The total energy correction for an atom still vanishes as $h^3$
on a uniform lattice, since the double occupancy of each site
decreases as $h^6$ and there are $1/h^3$ sites per unit volume.

Our gausslets vary in shape as well as size. In atoms they
tend to be narrow in the radial direction and broad along a
shell. The argument leading to Eq.~\eqref{eq:cube-energy} holds
for any fixed shape, so to second order the correction depends
on the shape of a gausslet but not on its size. The same is true
of the combination $w_i^2V_{ii}^3$, where $w_i$ is the integral
of the gausslet. For the cube $w_i=h^{3/2}$ and the powers of $h$
cancel. Among rectangular boxes the combination is largest for a
cube and decreases slowly as the box is distorted, so we use it to
describe the effect of shape.
A rough derivation following Scemama and
Savin\cite{ScemamaSavin2026Cusp} (Appendix~\ref{app:onsite})
suggests a correction proportional to $1/(w_i^2V_{ii}^3)$, and
we adopt this as a largely empirical form.

\subsection*{Working formulas}
With one adjustable parameter $\lambda$, our working equations
in atomic units are
\begin{align}
 w_i &= \int \varphi_i(\mathbf r)\,d^3r ,
 \label{eq:site-volume}\\
 b_i &= -\frac{\kappa}{w_i^2 V_{ii}^3},\qquad
          \kappa=\frac{32(\sqrt{2}-1)}{3\pi} ,
 \label{eq:site-estimate}\\
 d_i &= \lambda b_i,\qquad V_{ii}\longrightarrow V_{ii}+d_i .
 \label{eq:site-correction}
\end{align}
In Appendix~\ref{app:onsite} we obtain the value of $\kappa$
from the smooth potential of Fig.~\ref{fig:smoothing}(a).
We can calculate the $b_i$ before putting any electrons on
the lattice. We use Eq.~\eqref{eq:site-estimate} for the
variation from site to site and fit $\lambda$ to IEPA pair
energies. In our smaller atomic bases a constant $b_i$ would
about double the errors that remain in the opposite-spin
core--valence pair energies after the fit.

Far from the nuclei the gausslets are large, and there
$V_{ii}+d_i$ can become negative, since $V_{ii}$ falls as $1/h$ while
$b_i$ hardly depends on $h$. Two electrons might then bind far from
any nucleus. To prevent this we recommend setting $V_{ii}+d_i$ to
zero wherever it is negative. We did not do so in this work, but it
would not have affected our results (Appendix~\ref{app:uncertainties}).

\section{Determining the correction from IEPA}
\label{sec:pairs}
We now discuss using the adjustable parameter $\lambda$
to make pair correlation energies from IEPA on the finite
lattice match their CBS values.
First, we need to define the pair energies.
Starting from the HF state, we unfreeze a pair $p$ of
electrons, allowing them to excite into all the unoccupied
orbitals while the other electrons remain frozen.
If the total energy changes from $E_{\rm HF}$ to $E_p$,
the pair correlation energy is
\begin{equation}
 J_p=E_p-E_{\rm HF}.
 \label{eq:pair-anchor}
\end{equation}
For atoms we take the CBS limit of $J_p$ as our reference,
$J_p^{\rm ref}=J_p^{\rm CBS}$. For molecules we estimate
this limit on a finer lattice, where we also correct the
interaction (Sec.~\ref{sec:molecules}).
In the finite basis we have already
matched $E_{\rm HF}$ to its CBS value (Sec.~\ref{sec:basis}),
so the error in $J_p$ is just the error in $E_p$.
We now include $\hat W$ in the interaction between the
two active electrons, obtaining a total energy $E_p^W$.
We would like the corrected pair energy
\begin{equation}
 J_p^W=E_p^W-E_{\rm HF}
 \label{eq:pair-W}
\end{equation}
to match $J_p^{\rm ref}$. Even in the HF determinant $\hat W$
lowers the energy. We count this lowering as part of the missing
correlation energy and therefore leave $\hat W$ out of $E_{\rm HF}$.

A single $\lambda$ will generally give a poor fit to the
individual pair energies. Fitting a separate $\lambda_i$ for
each gausslet, with $d_i=\lambda_i b_i$, would leave the fit
vastly underdetermined. In a closed shell we can localize the
occupied orbitals and fit one $\lambda$ to the pair energy of
each doubly occupied orbital. In LiH, for example, we have
one parameter for the Li $1s^2$ pair and one for the bond.

In an open shell there may be no natural way to pair up
the electrons. Consider the five valence electrons of N, four with
spin up and one with spin down. Localizing the four occupied up-spin
valence orbitals gives four
$sp^3$ hybrids pointing to the corners of a tetrahedron.
The down-spin electron is in the $2s$ orbital, which overlaps equally
with all four hybrids, so there is no reason to pair it with one
hybrid rather than another. We can simply correlate the down-spin
electron in turn with each of the four up-spin electrons and fit one
$\lambda$ to the sum of the four pair energies.

These examples suggest the following general rules.
\begin{enumerate}
\setlength{\itemsep}{2pt}
\item Localize the occupied HF orbitals, keeping the
cores separate. In unrestricted HF (UHF) localize the
two spins independently. Group the orbitals by the
region they occupy, such as a core, a bond or a valence
shell. A single doubly occupied orbital can form a group.
\item Choose one $\lambda$ per group to match the
sum of the reference energies of all opposite-spin
pairs in it.
\item On each gausslet average the $\lambda$'s of the groups,
weighting each group by its HF occupation of the gausslet. Impose
the spatial symmetry of the system on these weights.
\item Add to the total energy a constant $C$ to supply whatever is
still missing from the IEPA energy, including contributions from pairs
in different groups and from parallel-spin pairs.
\end{enumerate}

To apply rule 3, let $\rho_i^a$ be the HF occupation of gausslet
$i$ summed over both spins in group $a$. Each electron counts
once. The down-spin $2s$ electron of N, for example, contributes
once to the valence occupation even though it enters four pair
calculations. With a bar denoting a spatial average, the parameter
$\lambda_a$ of each group enters the correction through
\begin{equation}
 \lambda_i=\sum_a f_i^a\lambda_a,\qquad
 f_i^a=\frac{\bar\rho_i^a}{\sum_c\bar\rho_i^c},\qquad
 d_i=\lambda_i b_i .
 \label{eq:pairrule}
\end{equation}
Near the nucleus of an atom most of the occupation comes from
the $1s$ electrons, so $\lambda_i$ is close to the core value.
It changes smoothly to the valence value as we move outward.

We average the occupations over each radial shell to avoid
favoring a particular orientation of the hybrids or of a $P$
state. All the gausslets on a shell then have the same
$\lambda_i$. On shells with 12 or 24 angular gausslets they
also have the same $d_i$. Shells with 32 or 72 have two
inequivalent types of gausslets. A common $\lambda_i$ preserves
the slight difference in $d_i$ due to the different $b_i$'s.

For a molecule we use the symmetry of the nuclei. In a
diatomic along the $z$ axis, $\lambda_i$ should depend only
on $z$ and the distance from the axis. In Be$_2$, with
the origin at the midpoint, we also require the same
$\lambda_i$ at $z$ and $-z$. A Cartesian grid does not have the full
rotational symmetry about the axis, so we impose only those rotations
and reflections that map the grid onto itself.

For rule 2, let $\mathcal P_a$ contain all the opposite-spin pairs
with both electrons in group $a$. We determine the $\lambda_a$'s
by requiring
\begin{equation}
 \sum_{p\in\mathcal P_a} J_p^W
 =\sum_{p\in\mathcal P_a} J_p^{\rm ref}.
 \label{eq:groupfit}
\end{equation}
If two groups are equivalent by symmetry, such as the two cores in
Be$_2$, we use a common $\lambda$ for them and fit the combined sum. A
group with electrons of only one spin, such as the single $2s$ electron
of Li, has no opposite-spin pair. We can include it in
a larger group or use its pairs with another group,
as we do below for Li.

Pair energies depend on the occupied orbitals. For every pair,
including those used only in rule 4, we use the same localization
and orientation conventions as in the reference calculation.
For Li through Ne we extrapolate the pair energies from fine
lattices with the uncorrected interaction (Appendix~\ref{app:cbs}).
He has only one pair and IEPA is exact. Matching its pair energy
to the CBS value thus gives the exact total energy of He.

The fits are coupled because electrons in different groups can
occupy the same gausslet. For trial $\lambda_a$'s we construct
$\hat W$ from Eq.~\eqref{eq:pairrule} and solve the two-electron
problems. By the Hellmann--Feynman theorem the double occupancies
of the active electrons in pair $p$ give
\begin{equation}
 \frac{\partial J_p^W}{\partial\lambda_a}
 =\sum_{i\in{\cal G}} b_i f_i^a
 \langle n_{i\uparrow}n_{i\downarrow}\rangle_p .
 \label{eq:response}
\end{equation}
We sum these derivatives over the pairs in Eq.~\eqref{eq:groupfit},
adjust the $\lambda_a$'s and solve again until the sums of pair
energies agree with their reference values. The readjustment of
the pair wavefunction can be appreciable. For Be$_2$ in the $q=5$
basis, consider two opposite-spin valence electrons, one on each
atom. Solving for the pair with $\hat W$ gives an energy
$19.5\,\uHa$ lower than simply evaluating the corrected
Hamiltonian in the uncorrected pair wavefunction.

To see what remains for rule 4, consider the four $1s\,2s$
pairs in Be. Fitting $1s^2$ and $2s^2$ also changes the energies
of the two opposite-spin $1s\,2s$ pairs. For these we add only
what is still missing after the fit. Two electrons of parallel
spin cannot occupy the same gausslet, so for these pairs
$J_p^W=J_p$ and we add the entire missing energy. Summing over
opposite-spin (OS) and parallel-spin (SS, for same-spin) pairs gives
\begin{align}
 C&=\sum_{p\in{\rm OS}}(J_p^{\rm ref}-J_p^W)
       +C_{\rm SS},\label{eq:pairconst}\\
 C_{\rm SS}&=\sum_{p\in{\rm SS}}(J_p^{\rm ref}-J_p) .
 \label{eq:ss}
\end{align}
Each pair enters once. Each sum fitted in
Eq.~\eqref{eq:groupfit} contributes zero to $C$, so $C$ comes only from
opposite-spin pairs in different groups and from parallel-spin pairs.

\subsection*{Pairs in different groups}
The $1s^2$ and $2s^2$ pairs in Be sample quite different
regions of space. Fitting their energies in the 12/24/12
basis gives $\lambda_c=0.82$ in the core and $\lambda_v=0.61$
in the valence shell. The two opposite-spin $1s\,2s$ pairs
test the interpolation between these values where the orbitals
overlap [Eq.~\eqref{eq:pairrule}]. With the uncorrected interaction
each is missing $18.2\,\uHa$ of correlation energy. With $\hat W$
only $2.2\,\uHa$ is missing, although neither pair entered the fit.

In N we fit the $1s^2$ energy and the sum of the four
valence pair energies. This leaves five opposite-spin
pairs with one electron in the core and one in the valence shell.
In the same
12/24/12 basis, $\hat W$ reduces the error in the sum
of these five pair energies from 180 to $15\,\uHa$. For every atom
from B through F the interaction accounts for 91--93\%
of the missing opposite-spin core--valence correlation
energy in this basis (Table~\ref{tab:rules}).

\subsection*{The fit used for the atomic total energies}
We calculated the atomic total energies of Sec.~\ref{sec:atoms}
before settling on the above rules. We fitted $\lambda_c$ and
$\lambda_v$ to the $1s^2$ energy and the sum of \emph{all}
opposite-spin pair energies, including the core--valence pairs.
In Li the only opposite-spin pair besides $1s^2$ is
$1s_\downarrow\,2s_\uparrow$, so it determines $\lambda_v$.
With this fit only $C_{\rm SS}$ remains to be added.

We also used the occupations of the individual gausslets
without averaging over a shell. For B through F in the two
smallest bases the two prescriptions give nearly the same
interaction. To first order we estimate that switching to the
four rules would change the total energies by at most about
$2\,\uHa$ (Appendix~\ref{app:rules}).

\begin{figure}[!b]
\centering
\begin{tikzpicture}[x=.029cm,y=.75cm,font=\footnotesize]
\foreach \v in {-150,-100,-50,0}{
  \draw[black!20] (\v,0)--(\v,3.2);
  \node[below] at (\v,0) {$\v$};}
\draw[black!65] (0,0)--(0,3.2);
\foreach \y/\kind/\size/\pair/\beyond in
 {2.4/Radial/973/-159.26/4.15,.9/Angular/1049/-48.86/0.26}{
  \node[align=right,anchor=east] at (-165,\y) {\kind\\$869\to\size$};
  \fill[lake] (0,\y+.05) rectangle (\pair,\y+.55);
  \node[white,anchor=east] at (0,\y+.30) {$\pair$};
  \draw[rust,line width=.55pt,fill=rust] (0,\y-.55) rectangle (\beyond,\y-.05);
  \node[anchor=west,rust] at (\beyond,\y-.3) {$+\beyond$};}
\draw[black!60] (-165,0)--(28,0);
\node at (-68,-.95) {Energy change ($\uHa$)};
\node[lake] at (-119,3.58) {Pair sum};
\node[rust] at (-23,3.58) {Beyond IEPA};
\end{tikzpicture}
\caption{\label{fig:refine}Changes in the energy of carbon when we
enlarge a basis of 869 functions, adding either radial functions (973
in all) or angular functions (1049 in all). The blue bars show the
change in the IEPA pair sum and the orange bars the change in
the correlation energy beyond IEPA,
$D=E_{\rm CCSD(T)}-E_{\rm IEPA}$. The two changes have opposite signs.
All the calculations use the uncorrected interaction and the same choice
of occupied orbitals.}
\end{figure}
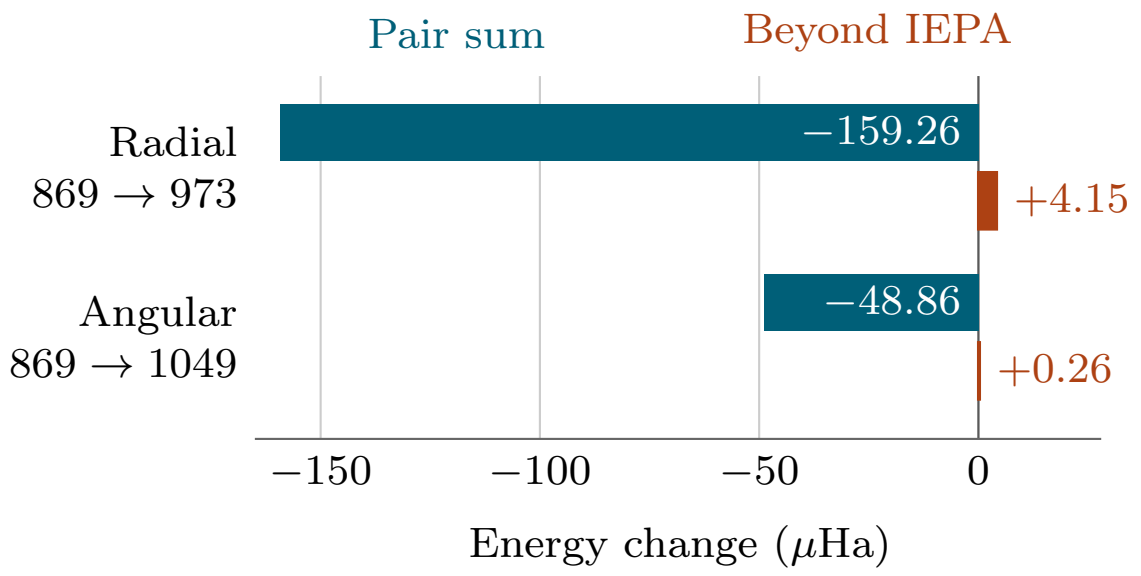

\section{Correlation beyond IEPA}
\label{sec:remainder}
IEPA treats the pairs independently, so it leaves out the effect of
correlating one pair on all the others. In Be, for example,
correlating the two $1s$ electrons can change
the size of the $1s$ shell and hence the field seen by
the $2s$ electrons. In calculating the $1s^2$ pair energy
we leave the $2s$ orbital unchanged. When we come to
calculate the $2s^2$ pair energy we put the $1s$ electrons
back in their HF orbital. Thus we miss the readjustment
of the valence shell to the change in the core. The resulting error
in the total energy can be large. For a basis set correction, however,
what matters is how much this error \emph{changes} as we enlarge the
basis.

Let $E$ be the energy obtained by correlating all the
electrons together, in principle by FCI. Correlating
one pair at a time gives
\begin{equation}
 E_{\rm IEPA}=E_{\rm HF}+\sum_p J_p .
\end{equation}
We call the difference between these two energies,
\begin{equation}
 D=E-E_{\rm IEPA},
 \label{eq:D}
\end{equation}
the correlation energy beyond IEPA.

Since the HF energies agree, the error due to the finite
basis separates into two terms,
\begin{equation}
 E-E_{\rm CBS}
 =\underbrace{\sum_p(J_p-J_p^{\rm CBS})}_{\text{error in the pair sum}}
 +\underbrace{D-D_{\rm CBS}}_{\text{error beyond IEPA}} .
 \label{eq:split}
\end{equation}
We can calculate the first term by correlating only two
electrons at a time. The second can be small even if $D$
itself is large, provided $D$ changes little with the basis.

Figure~\ref{fig:refine} shows how the two terms change when we
enlarge an 869-function basis for carbon. We use the uncorrected
interaction and calculate $E$ by coupled cluster with singles, doubles
and perturbative triples [CCSD(T)]. Adding more radial functions
lowers the pair sum by $159\,\uHa$ and \emph{raises} $D$ by only
$4\,\uHa$. Adding more angular functions lowers the pair sum by
$49\,\uHa$ and changes $D$ by only $0.3\,\uHa$. Nearly all of the
change in the energy is thus in the pair sum.

\subsection{Correcting the energy or the Hamiltonian}
The simplest correction is to calculate the energy $E_0$ of all
the electrons with $\hat H_0$ and add the missing IEPA energy
$\Delta E$,
\begin{equation}
 E_{\rm add}=E_0+\underbrace{\sum_p(J_p^{\rm ref}-J_p)}_{\Delta E} .
 \label{eq:add}
\end{equation}
With CBS pair energies as references, this additive correction
removes the first term in Eq.~\eqref{eq:split}, leaving an error
$D_0-D_{\rm CBS}$, where $D_0$ is the value of $D$ for $\hat H_0$.
Any error in the sum of the reference pair energies adds directly
to this.

Alternatively, in OSPC we calculate the energy $E_W$ of all the
electrons with the corrected Hamiltonian
\begin{equation}
 \hat H_W=\hat H_0+\hat W+C .
\end{equation}
In a pair calculation $\hat W$ acts only between the two
active electrons. Thus the corrected IEPA energy is
$E_{\rm HF}+\sum_p J_p^W+C$. With $C$ from
Eq.~\eqref{eq:pairconst}, this is just $E_{\rm IEPA}+\Delta E$.
In the many-electron calculation $\hat W$ acts between all
opposite-spin electrons. Since the two procedures give the same
IEPA energy, their difference comes entirely from correlation
beyond IEPA,
\begin{equation}
 E_W-E_{\rm add}=D_W-D_0 ,
 \label{eq:diagnostic}
\end{equation}
where $D_W=E_W-(E_{\rm HF}+\sum_p J_p^W+C)$. The constant
$C$ cancels out of $D_W$.

The cusp condition is universal, but how well we can resolve
the cusp depends on the local spacing of the gausslets.
Correcting the interaction locally lets the wavefunction
adjust where the basis is deficient. Consider Be again.
In a coarse basis the two $1s$ electrons have difficulty
avoiding one another at short distances, but they can still
reduce their repulsion by expanding the orbital. With $\hat W$
there is less to be gained by doing so. The $1s$ shell can
contract and the $2s$ electrons can readjust to the change
in the core.

Stretching H$_2$ provides another example. Even a coarse basis can
describe one electron on each atom. A higher resolution
basis is required to describe accurately how the electrons
avoid one another when both are in the bonding region. In a coarse
basis with the uncorrected interaction, the energy of having both
electrons there is too high.
The calculation may thus favor keeping them on different atoms
(left--right correlation) at too short a bond length. Adding
$\Delta E$ to the energy does nothing to correct this effect. However,
reducing the on-site repulsion to mimic how the electrons avoid
one another in the bonding region should allow them to
spend the appropriate amount of time there, yielding a
more realistic wavefunction.

It is these physical considerations that lead us to
strongly favor correcting the Hamiltonian wherever feasible. The
total energy alone may not show the advantage. H$_2$ has only one pair,
so IEPA is exact. If we fit
to the exact pair energy at each separation, both
treatments give the exact energy. But only correcting the Hamiltonian
attempts to improve the wavefunction.

\subsection{Solving the finite Hamiltonian}
\label{sec:solvers}
For either Hamiltonian we usually have to estimate the FCI
energy. In C and Ne we found that the difference between FCI
and coupled cluster with full iterative triples (CCSDT)
converged much faster with the number of orbitals than either
energy separately.\cite{White2026GaussletSolvers} Here we use
this idea to go from CCSD(T) to CCSDT and from CCSDT to FCI.
To the energy at the lower level $L$ in all $N$ orbitals we
add an \emph{increment}, the difference between the two levels
in $K$ orbitals,
\begin{equation}
 E_{\rm high}(N)\simeq E_L(N)+[E_{\rm high}(K)-E_L(K)].
 \label{eq:solver-increment}
\end{equation}
The two energies in the increment refer to the same Hamiltonian
in the same $K$ orbitals. We keep all occupied orbitals
and add virtual natural orbitals as we increase $K$.
Where direct FCI is too expensive we estimate its energy
by the density matrix renormalization group (DMRG)
or semistochastic heat-bath configuration interaction (SHCI).

Since double excitations already allow two electrons to avoid
one another at short distances, we might expect CCSD(T) to
account for much of the change in energy due to $\hat W$.
In carbon, for example, we compared
the SHCI estimates of FCI minus CCSDT in 47 orbitals with and without
the two-parameter correction. They differ by $3.06\,\uHa$ in the 209-function basis
and by only $0.47\,\uHa$ in the 869-function basis.
We therefore often use the same increments with and without $\hat W$,
and for different fits, in a given basis
(Appendix~\ref{app:uncertainties}).

We constructed the bases with \texttt{GaussletBases.jl}\cite{GaussletBasesJL} and used our own programs for the
IEPA calculations and fits. We used PySCF\cite{Sun2020PySCF}
for direct FCI and for coupled cluster in the smaller orbital
spaces, and Arrow\cite{Holmes2016HCI,Sharma2017SHCI,Li2018SHCI}
for SHCI.

\begin{figure*}[!t]
\centering
\begin{tikzpicture}
\pgfplotsset{rowerror/.style={
scale only axis,width=7.22cm,height=5.18cm,
xmin=2.55,xmax=10.45,xtick={3,4,5,6,7,8,9,10},
xticklabels={Li,Be,B,C,N,O,F,Ne},
ymajorgrids,grid style={black!12},axis line style={black!60},
tick align=inside,xtick style={draw=none},
tick label style={font=\footnotesize},label style={font=\small},
mark size=2.1pt,title style={font=\small,yshift=-2pt}}}
\newcommand{\refshade}[4]{%
  \fill[black!6] (axis cs:#1,#3) rectangle (axis cs:#2,#4);
  \draw[black!57,line width=1.05pt] (axis cs:#1,#4)--(axis cs:#2,#4);}
\begin{semilogyaxis}[rowerror,
name=overview,ymin=.065,ymax=48000,ytick={.1,1,10,100,1000,10000},
yticklabels={0.1,1,10,100,1000,{10\,000}},
title={(a) Absolute error ($\uHa$)}]
\refshade{5.71}{6.29}{0.065}{7}
\refshade{6.71}{7.29}{0.065}{4.6}
\refshade{7.71}{8.29}{0.065}{23.6}
\refshade{8.71}{9.29}{0.065}{12.4}
\refshade{9.71}{10.29}{0.065}{7.05}
\addplot[thick,rust,mark=*,dashed,mark options={solid}] coordinates
{(3,1070.4)(4,1505.3)(5,2957.9)(6,5280.29)(7,8491.971)(8,12975.44)(9,17993.5676)(10,23694.694)};
\addplot[thick,rust,mark=*] coordinates
{(3,0.9)(4,5.8)(5,31.32)(6,317.05)(7,495.781828)(8,211.381482)(9,95.471836)(10,511.635843)};
\addplot[rust,only marks,mark=*,mark options={fill=white,solid},forget plot] coordinates {(9,95.471836)(10,511.635843)};
\addplot[thick,lake,mark=square*,dashed,mark options={solid}] coordinates
{(3,111.24)(4,175.41)(5,390.4)(6,633.05)(7,1021.89164)(8,1843.72395)(9,2684.4109)(10,3648.0127)};
\addplot[thick,lake,mark=square*] coordinates
{(3,0.14)(4,0.67)(5,5)(6,3.47)(7,9.909917)(8,27.970424)(9,42.495307)(10,31.219755)};
\end{semilogyaxis}
\begin{semilogyaxis}[rowerror,
name=fraction,at={(overview.south east)},anchor=south west,xshift=1.55cm,
ymin=.008,ymax=5907,ytick={.01,.1,1,10,100,1000},
yticklabels={0.01,0.1,1,10,100,1000},
title={(b) Fractional error (ppm)}]
\refshade{5.71}{6.29}{0.008}{0.18496547}
\refshade{6.71}{7.29}{0.008}{0.084265911}
\refshade{7.71}{8.29}{0.008}{0.31438490}
\refshade{8.71}{9.29}{0.008}{0.12433082}
\refshade{9.71}{10.29}{0.008}{0.054677466}
\addplot[thick,rust,mark=*,dashed,mark options={solid}] coordinates
{(3,143.138722)(4,102.629264)(5,119.977114)(6,139.524476)(7,155.561668)(8,172.850948)(9,180.415723)(10,183.768202)};
\addplot[thick,rust,mark=*] coordinates
{(3,0.120352065)(4,0.395435946)(5,1.27038886)(6,8.37761473)(7,9.08206682)(8,2.815896)(9,0.957265434)(10,3.96807821)};
\addplot[rust,only marks,mark=*,mark options={fill=white,solid},forget plot] coordinates {(9,0.957265434)(10,3.96807821)};
\addplot[thick,lake,mark=square*,dashed,mark options={solid}] coordinates
{(3,14.8755152)(4,11.9592102)(5,15.835243)(6,16.7274846)(7,18.7197022)(8,24.5609731)(9,26.9157259)(10,28.2927788)};
\addplot[thick,lake,mark=square*] coordinates
{(3,0.0187214323)(4,0.0456796697)(5,0.202807927)(6,0.0916900271)(7,0.181536562)(8,0.372605038)(9,0.426086794)(10,0.242130084)};
\end{semilogyaxis}
\node[anchor=south,font=\footnotesize] at ([xshift=7.995cm,yshift=21pt]overview.north west) {%
\tikz{\draw[rust,thick,dashed] (0,0)--(.61,0);\fill[rust] (.305,0) circle (2.1pt);}\enspace$N\simeq200$, uncorrected\qquad
\tikz{\draw[rust,thick] (0,0)--(.61,0);\fill[rust] (.305,0) circle (2.1pt);}\enspace$N\simeq200$, corrected\qquad
\tikz{\draw[lake,thick,dashed] (0,0)--(.61,0);\fill[lake] (.234,-.071) rectangle (.376,.071);}\enspace$N\simeq850$, uncorrected\qquad
\tikz{\draw[lake,thick] (0,0)--(.61,0);\fill[lake] (.234,-.071) rectangle (.376,.071);}\enspace$N\simeq850$, corrected};
\node[anchor=north,font=\footnotesize] at ([xshift=7.995cm,yshift=-15pt]overview.south west)
{\tikz{\fill[black!6] (0,0) rectangle (.5,.18);\draw[black!57,line width=1.05pt] (0,.18)--(.5,.18);}\enspace Uncertainty of the reference energies (see caption)};
\end{tikzpicture}
\caption{\label{fig:overview}Errors in atomic total energies with the
uncorrected (dashed) and corrected (solid) interactions.
(a) $|E-E_{\rm ref}|$.
(b) The same error divided by $|E_{\rm ref}|$, in parts per million.
Open circles indicate energies below the reference. The small bases
have 12 angular functions per shell ($N=194$--221), the large ones
12/32/72 ($N=829$--881).
Reference energies are from Table~\ref{tab:hflimits} for Li through C
and Jiang \textit{et al.}\ (Table~\ref{tab:absolute}) for N through Ne.
The top of each gray band indicates the estimated reference uncertainty
for C, the largest change on varying the zero-variance extrapolation
for N, O and F (Appendix~\ref{app:uncertainties}), or the statistical
uncertainty for Ne. The variational bias for Ne is unknown. For Li,
Be and B the uncertainties are about $0.1\,\uHa$ or less and are omitted.}
\end{figure*}
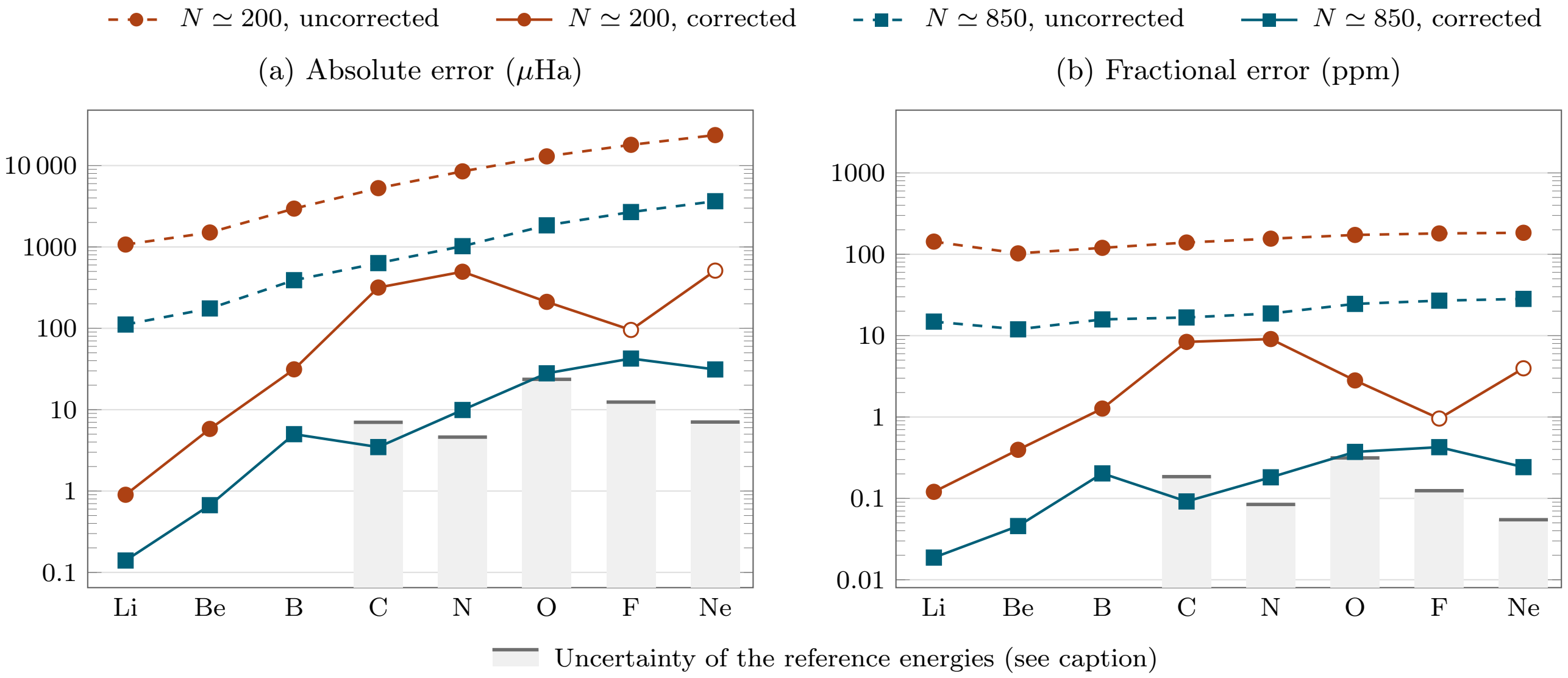

\emph{Use of AI tools.} The author used Anthropic's Claude
and OpenAI's Codex to develop and test the programs and
coordinate the calculations. Claude helped design comparisons,
analyze the basis dependence of the pair energies and assess
the extrapolations. Codex checked the numerical results against
the calculation records and prepared figures. Claude and Codex
both helped draft and revise the manuscript. Google Gemini also
assisted with review of the draft. The author directed the research,
chose the methods and takes responsibility for the results
and the manuscript.

\section{First-row atoms}
\label{sec:atoms}
Figure~\ref{fig:overview} compares the total energies of Li through Ne
with and without the correction to the interaction. For each atom we
keep the radial gausslets fixed and vary the angular basis. With
12 functions on every shell, 12/24/12, 24 on every shell and
12/32/72 we have about 200, 330, 410 and 850 functions, respectively.
In each basis we fit the core and valence parameters to the $1s^2$
energy and the sum of all opposite-spin pair energies
(Sec.~\ref{sec:pairs}).

For every atom, correcting the interaction in the smallest basis
gives a more accurate total energy than increasing the basis to
about 850 functions without the correction. With just 194 functions
the estimated errors for Li and Be are about 1 and $6\,\uHa$,
respectively. By the end of the row the errors in the smallest
bases can be as large as half a millihartree.

Much of the increase in the uncorrected error across
the row disappears when we divide by the magnitude of
the total energy [Fig.~\ref{fig:overview}(b)]. In the
largest bases the fractional errors without the correction range from
12 to 28 parts per million. With the correction, the energies agree
with their reference values to a few parts in $10^7$.
At this level uncertainties in both the reference calculations
and our estimates of the higher excitations become important
(Appendix~\ref{app:uncertainties}).

In the rest of this section we analyze the results summarized
in Fig.~\ref{fig:overview}.

\subsection{Fitting pair energies}
\label{sec:fitchecks}
\begin{figure}[!htbp]
\centering
\definecolor{gold}{RGB}{211,153,31}
\begin{tikzpicture}[x=1mm,y=1mm, every node/.style={inner sep=0pt,font=\footnotesize}]
\fill[rust] (0,44) rectangle (2.5,46);
\node[anchor=west] at (3.4,45) {Same $sp^3$ hybrid};
\fill[lake] (28,44) rectangle (30.5,46);
\node[anchor=west] at (31.4,45) {Different $sp^3$ hybrids};
\fill[gold] (62.5,44) rectangle (65,46);
\node[anchor=west] at (65.9,45) {Core--valence};
\node[] at (42.0000,39.5000) {Ne\qquad Error summed over equivalent pairs ($\mu{\rm Ha}$)};
\node[] at (32.0000,34.6000) {Too much correlation};
\node[] at (68.0000,34.6000) {Too little correlation};
\node[anchor=east] at (13.7000,28.7000) {12};
\fill[rust] (50.0000,26.1500) rectangle (19.0409,31.2500);
\node[font=\scriptsize,text=white] at (34.5204,28.7000) {$-352$};
\fill[lake] (50.0000,26.1500) rectangle (69.4904,31.2500);
\node[font=\scriptsize,text=white] at (59.7452,28.7000) {$+221$};
\fill[gold] (69.4904,26.1500) rectangle (80.9570,31.2500);
\node[font=\scriptsize,text=black] at (75.2237,28.7000) {$+130$};
\node[anchor=east] at (13.7000,17.4000) {12/24/12};
\fill[rust] (50.0000,14.8500) rectangle (34.3712,19.9500);
\node[font=\scriptsize,text=white] at (42.1856,17.4000) {$-18$};
\fill[lake] (34.3712,14.8500) rectangle (21.0445,19.9500);
\node[font=\scriptsize,text=white] at (27.7078,17.4000) {$-15$};
\fill[gold] (50.0000,14.8500) rectangle (78.9555,19.9500);
\node[font=\scriptsize,text=black] at (64.4778,17.4000) {$+33$};
\node[anchor=east] at (13.7000,10.4000) {24};
\fill[rust] (50.0000,7.8500) rectangle (31.8509,12.9500);
\node[font=\scriptsize,text=white] at (40.9254,10.4000) {$-21$};
\fill[lake] (31.8509,7.8500) rectangle (16.5072,12.9500);
\node[font=\scriptsize,text=white] at (24.1790,10.4000) {$-17$};
\fill[gold] (50.0000,7.8500) rectangle (83.4963,12.9500);
\node[font=\scriptsize,text=black] at (66.7482,10.4000) {$+38$};
\node[anchor=east] at (13.7000,3.4000) {12/32/72};
\fill[rust] (50.0000,0.8500) rectangle (48.5828,5.9500);
\draw[black,thin] (49.2914,1.6000) -- (47.2914,-0.9500);
\node[anchor=east,font=\scriptsize] at (47.0414,-1.1500) {$-2$};
\fill[lake] (48.5828,0.8500) rectangle (41.1560,5.9500);
\node[font=\scriptsize,text=white] at (44.8694,3.4000) {$-8$};
\fill[gold] (50.0000,0.8500) rectangle (58.8436,5.9500);
\node[font=\scriptsize,text=black] at (54.4218,3.4000) {$+10$};
\draw[black!65,thin] (50.0000,0.3500) -- (50.0000,20.4000);
\draw[black!65,thin] (50.0000,25.9500) -- (50.0000,31.6000);
\draw[black!35,thin] (0.0000,23.1000) -- (25.0000,23.1000);
\draw[black!35,thin] (75.0000,23.1000) -- (85.0000,23.1000);
\node[font=\scriptsize] at (50.0000,23.1000) {Horizontal scale expanded $10\times$ below};
\end{tikzpicture}
\caption{\label{fig:pairs}Errors in the opposite-spin pair energies
of Ne after fitting $\lambda_c$ and $\lambda_v$. The labels at the left
give the number of angular functions per shell in each of the four
bases. Each segment is the error $J_p^W-J_p^{\rm CBS}$ of the corrected pair
energies, summed over all the pairs of one type. A negative value means too much correlation
energy. The fit reproduces the $1s^2$ pair energy,
which is not shown, and the sum of all the opposite-spin pair energies.
The errors in each basis therefore cancel apart from rounding.}
\end{figure}
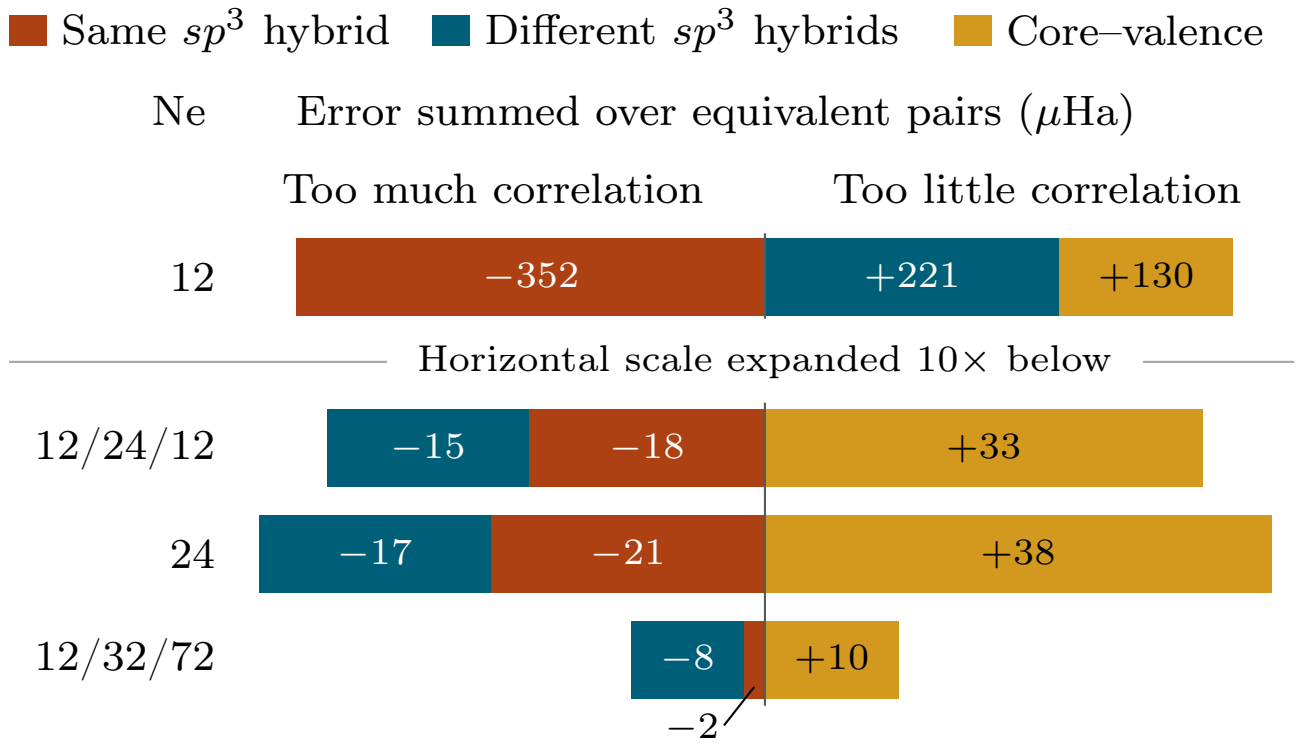

We first compare the corrected energies of individual pairs with
their CBS values, using Ne as an example. We fit only the $1s^2$
energy and the sum of all 25 opposite-spin pair energies, so the
errors in the other 24 must cancel. Localizing the valence orbitals
gives four $sp^3$ hybrids. Four of the 24 pairs have both electrons
in the same hybrid, twelve have them in different hybrids and eight
are core--valence pairs. Figure~\ref{fig:pairs} shows the errors
summed over the pairs of each type. In the smallest basis, with
12 angular functions on every shell,
each pair in the same hybrid gains about $88\,\uHa$ too much
correlation energy, or $352\,\uHa$ for all four. Electrons in
different hybrids are less likely to meet on the same gausslet,
where our correction acts, and gain too little. The core--valence
pairs also gain too little.

In the 12/24/12 basis the errors that cancel are about ten times
smaller. The valence pairs of both types now gain too much
correlation energy, by $33\,\uHa$ in total, and the core--valence
pairs gain $33\,\uHa$ too little. This basis differs from the
smallest one in two ways. It has twice as many angular functions
per shell in the valence region, and it includes the five residual
functions that the smallest Ne basis omits.

To see how much the total energy depends on the way these errors
are divided among the pairs, we also fitted a single $\lambda$ to
the sum of all the opposite-spin pair energies, without fitting
the $1s^2$ energy separately. In the smallest Ne basis the $1s^2$
pair then gains $225\,\uHa$ too little correlation energy, and the
other 24 pairs together gain $225\,\uHa$ too much. Yet the CCSD(T)
energy is only $7\,\uHa$ higher than with $\lambda_c$ and
$\lambda_v$. In the 12/24/12 basis and the basis with 24 functions
on every shell, the fits with one and two parameters give CCSD(T)
energies within $1\,\uHa$ of each other for every atom from Li
through Ne.

What does matter is the sum of the pair energies. For Be through
Ne in the same two bases, we also fitted $\lambda_c$ and
$\lambda_v$ without constraining the sum. This was a least-squares
fit to the mean energy of each type of opposite-spin pair, weighted
by the number of pairs of that type. The sum then came out up to
$36\,\uHa$ higher than in our usual fit, and the CCSD(T) energy was
higher by nearly the same amount. Adding a constant to restore the
sum brought the CCSD(T) energies of the two fits within $1\,\uHa$
of each other.

\subsection{Atomic total energies}
For atomic total energies, adding the missing IEPA energy, which
gives $E_{\rm add}$, works about as well as changing the interaction,
which gives $E_W$ (Table~\ref{tab:atomerrors}).
There is a systematic difference, however. From B through Ne,
$E_W$ lies above $E_{\rm add}$ in both the smallest and the largest
bases. In carbon, for example, $E_{\rm add}$ is too high in the
smallest basis and too low in the largest. The error of $E_W$ is
thus larger than that of $E_{\rm add}$ in the smallest basis but
much smaller in the largest.

\begin{table}[!htbp]
\caption{\label{tab:atomerrors}Signed errors $E-E_{\rm ref}$ in
atomic total energies, in $\uHa$, for the two ways of supplying the
same missing IEPA energy. The bases
are labeled by the number of angular functions per shell, and $N$ is
the approximate total number of functions. All
the energies include the increments beyond CCSD(T) in
Appendix~\ref{app:uncertainties}. The reference energies and their
uncertainties are those of Fig.~\ref{fig:overview}.}
\begin{ruledtabular}
\footnotesize
\setlength{\tabcolsep}{2pt}
\begin{tabular}{lcc@{\hspace{8pt}}cccc}
 & \multicolumn{2}{c}{Additive ($E_{\rm add}$)}
 & \multicolumn{4}{c}{OSPC ($E_W$)}\\
\cmidrule(lr){2-3}\cmidrule(lr){4-7}
Basis & 12 & 12/32/72 & 12 & 12/24/12 & 24 & 12/32/72\\
$N\simeq$ & 200 & 850 & 200 & 330 & 410 & 850\\\hline
Li & $\phantom{00}{+}0.1$ & $\phantom{00}\phantom{+}0.0$ & $\phantom{00}{+}0.9$ & $\phantom{00}{+}0.3$ & $\phantom{00}{+}0.3$ & $\phantom{00}{+}0.1$\\
Be & $\phantom{0}{+}16\phantom{.0}$ & $\phantom{00}{+}1.2$ & $\phantom{00}{+}5.8$ & $\phantom{00}{+}2.1$ & $\phantom{00}{+}1.8$ & $\phantom{00}{+}0.7$\\
B & $\phantom{0}{-}27\phantom{.0}$ & $\phantom{00}{-}4.6$ & $\phantom{0}{+}31\phantom{.0}$ & $\phantom{0}{+}11\phantom{.0}$ & $\phantom{00}{+}9.9$ & $\phantom{00}{+}5.0$\\
C & ${+}186\phantom{.0}$ & $\phantom{0}{-}19\phantom{.0}$ & ${+}317\phantom{.0}$ & $\phantom{0}{+}30\phantom{.0}$ & $\phantom{0}{+}28\phantom{.0}$ & $\phantom{00}{+}3.5$\\
N & ${+}232\phantom{.0}$ & $\phantom{0}{-}32\phantom{.0}$ & ${+}496\phantom{.0}$ & $\phantom{0}{+}68\phantom{.0}$ & $\phantom{0}{+}64\phantom{.0}$ & $\phantom{00}{+}9.9$\\
O & ${-}125\phantom{.0}$ & $\phantom{0}{-}25\phantom{.0}$ & ${+}211\phantom{.0}$ & ${+}119\phantom{.0}$ & ${+}119\phantom{.0}$ & $\phantom{0}{+}28\phantom{.0}$\\
F & ${-}449\phantom{.0}$ & $\phantom{0}{-}14\phantom{.0}$ & $\phantom{0}{-}95\phantom{.0}$ & ${+}179\phantom{.0}$ & ${+}179\phantom{.0}$ & $\phantom{0}{+}42\phantom{.0}$\\
Ne & ${-}842\phantom{.0}$ & $\phantom{0}{-}19\phantom{.0}$ & ${-}512\phantom{.0}$ & ${+}215\phantom{.0}$ & ${+}215\phantom{.0}$ & $\phantom{0}{+}31\phantom{.0}$
\end{tabular}
\end{ruledtabular}
\end{table}

\begin{table}[!t]
\caption{\label{tab:absolute}Nonrelativistic ground-state
energies in Ha for infinite nuclear mass. The first two columns are
our results in the 12/32/72 bases, with the additive correction
($E_{\rm add}$) and with OSPC ($E_W$). Both columns include the same estimates
beyond CCSD(T) (Table~\ref{tab:increments}). We retain
extra digits to show the differences. Jiang \textit{et al.}\
give zero-variance extrapolations (LAVA-SE) for N, O and F
and a variational energy (LAVA) for Ne (Tables S3 and S4
of Ref.~\onlinecite{Jiang2025LAVA}). For N, O and F we use
the unrounded values supplied by the authors. The last two columns
are the earlier estimates of Chakravorty \textit{et al.}, from
Table~XI of Ref.~\onlinecite{Chakravorty1993}
and Table~I of the Supplement to Ref.~\onlinecite{Chakravorty1996}.}
\begin{ruledtabular}
\footnotesize
\setlength{\tabcolsep}{1pt}
\begin{tabular}{@{}lrrrrr@{}}
 & $E_{\rm add}$ & $E_W$ & Jiang \textit{et al.} & 1993 & 1996\\\hline
N & $-54.589129$ & $-54.589087$ & $-54.58909718$ & $-54.5892$  & $-54.5893$\\
O & $-75.067244$ & $-75.067191$ & $-75.06721912$ & $-75.0673$  & $-75.0674$\\
F & $-99.733936$ & $-99.733879$ & $-99.73392184$ & $-99.7339$  & $-99.7341$\\
Ne & $-128.937962$ & $-128.937912$ & $-128.9379431$ & $-128.9376$ & $-128.9383$
\end{tabular}
\end{ruledtabular}
\end{table}

For every atom the 12/24/12 basis and the basis with 24 angular
functions on every shell give values of $E_W$ within $4\,\uHa$ of
each other (Table~\ref{tab:atomerrors}). This might suggest that we
have reached the CBS limit. But in going from the first of these bases
to the second we have added functions only in the core and the tail.
We have added none
where the valence electrons are most likely to meet. Going on
to 12/32/72, with 72 functions in the valence region, lowers the
energies of O, F and Ne by another 90--180\,$\uHa$.

The corrected energies depend only weakly on the radial basis.
Refining the radial basis for F starting
from 881 functions lowers the CCSD(T) energy by $643\,\uHa$
without the correction, but by only $12\,\uHa$ after refitting
to the same pair energies (Appendix~\ref{app:uncertainties}).

For N through Ne we compare our energies in the largest bases
with those obtained by Jiang \textit{et al.}\ using neural network
wavefunctions\cite{Jiang2025LAVA} (Table~\ref{tab:absolute}).
For all four atoms their energy lies between $E_{\rm add}$ and
$E_W$, within $43\,\uHa$ of both. The agreement is remarkable
given the very different ways the two calculations describe
electron correlation. Our differences with the 1996 estimates of
Chakravorty \textit{et al.}\ are several times larger. We believe
the results of Jiang \textit{et al.}\ are considerably more
accurate than either the 1993 or the 1996 estimates.\cite{Chakravorty1993,Chakravorty1996}
For Ne their variational energy already lies $343\,\uHa$ below
the 1993 estimate.

We used the 1996 estimates through most of this work. By the
time we came across the preprint of Jiang \textit{et al.}\ we
had completed the pair fits and the many-electron calculations
in the large bases. Subsequent tests in smaller bases led us to
revise the triples extrapolation [Eq.~\eqref{eq:app-extrap}].
This raised both $E_W$ and $E_{\rm add}$ by 3, 16 and $27\,\uHa$ for N, O and F,
respectively, moving $E_W$ farther from the neural network
energies and $E_{\rm add}$ closer to them.

\section{Molecules}
\label{sec:molecules}
Our general prescription for applying the on-site pair correction works the same for a molecule as for an atom. We follow the rules of Sec.~\ref{sec:pairs}, for which we need good approximations to the IEPA pair energies in the CBS limit. For an atom we can look up these pair energies in Appendix~\ref{app:cbs}. For a molecule we would have to find the CBS limit for each geometry, which could be computationally expensive. We therefore introduce the \emph{atomic approximation}, in which we determine the correction for a molecule using only the pair energies of its atoms.

The atomic approximation can be used in two ways. First, we can apply it directly in the small basis where we correlate all the electrons, so that it gives the final correction. Second, we can apply it on a finer lattice to calculate the IEPA pair energies of the molecule, which then take the place of the CBS values when we fit the $\lambda$'s in the small basis. The finer lattice needs a smaller correction, so the atomic approximation should be good enough there. We test both uses in LiH and Be$_2$.

\subsection{The atomic approximation}
\label{sec:atomrule}
The CBS pair energies of an atom carry over from one basis to
another, but the $\lambda$'s make up for the deficiencies of a
particular basis. In the atomic approximation we therefore take the
pair energies from the atoms but fit the $\lambda$'s in the
molecular basis, as follows.

\begin{enumerate}
\item Calculate each atom $A$ separately in the full molecular
basis, leaving the functions of the other atoms in place as
ghosts. Fit $\lambda_A^c$ and $\lambda_A^v$ to the reference
$1s^2$ energy and the sum of the opposite-spin valence pair
energies of $A$.
\item On each gausslet average the parameters over the atoms,
weighting each by the HF occupation of the gausslet due to the
corresponding shell of the neutral atom.
\end{enumerate}

Thus, with $\rho_i^{A,c}$ and $\rho_i^{A,v}$ the core
and valence occupations of neutral atom $A$, we have
\begin{equation}
 \lambda_i=\frac{\sum_A(\rho_i^{A,c}\lambda_A^c
 +\rho_i^{A,v}\lambda_A^v)}
 {\sum_A(\rho_i^{A,c}+\rho_i^{A,v})}.
 \label{eq:atomrule}
\end{equation}
Near a nucleus the correction comes mainly from that atom.
In a bond both atoms contribute. When the atomic approximation gives
the final correction we omit $C$, since evaluating it would require
the molecular pair energies we are trying to avoid calculating.

Neither Li nor H has a valence pair. For Li we use the $\lambda$
fitted to $1s^2$ for the $2s$ electron as well. For H we fit to
the correlation energy of H$^-$, for which both the exact and HF
energies are known,\cite{FrolovSmith2003,Lehtola2019HF} but use
the occupation of neutral H in Eq.~\eqref{eq:atomrule}.

\subsection{LiH}
Table~\ref{tab:lih} gives results for LiH with $q=3$, 4 and 5 gausslets along each edge of a cubic shell. To obtain reference pair energies we applied the atomic approximation on a finer lattice with $q=7$ (4434 functions, Appendix~\ref{app:uncertainties}). In each of the three smaller bases we then fitted $\lambda_{\rm core}$ and $\lambda_{\rm bond}$ to the energies of the Li $1s^2$ pair and the bond pair. We call this the LiH fit. The localized bond orbital plays much the same role in this fit as the $2s$ orbital does in Be. Where the core and bond orbitals overlap, the reduction in repulsion also affects the two opposite-spin core--bond pairs. Only the energy still missing from these pairs and from the parallel-spin pairs goes into $C$.

\begin{table}[!htbp]
\caption{\label{tab:lih}Fitted values of $\lambda$, and energy errors in $\uHa$, for LiH at $R=3.015$ bohr. The $N$ functions include 42 residual Gaussians. The number in parentheses below $N$ is the total-energy error with the additive correction. We fit $\lambda_{\rm core}$ and $\lambda_{\rm bond}$ to the core and bond pair energies of the molecule (LiH fit) or to the $1s^2$ pair energies of Li and H$^-$ (atomic approximation, Sec.~\ref{sec:atomrule}). Only the LiH fit includes $C$. Pair errors are per opposite-spin pair and relative to $q=7$. Total-energy errors are relative to the clamped-nuclei value $-8.07054727\,\Ha$.\cite{Tung2011LiH}}
\begin{ruledtabular}
\footnotesize
\setlength{\tabcolsep}{2pt}
\begin{tabular}{@{}crlrrrrrr@{}}
 & $N$ & & & & & Core-- & & Total\\
$q$ & (additive) & Correction & $\lambda_{\rm core}$ & $\lambda_{\rm bond}$
 & Core & bond & Bond & energy\\\hline
3 & 498 & None & --- & --- & $+3630$ & $+60$ & $+2845$ & $+6612$\\
  & ($-19$) & Atomic & 2.43 & 4.87 & $-1$ & $-4$ & $+158$ & $+172$\\
  &     & LiH fit & 2.41 & 4.60 & 0 & $-8$ & 0 & $-16$\\\hline
4 & 927 & None & --- & --- & $+1204$ & $+31$ & $+1335$ & $+2594$\\
  & ($-16$) & Atomic & 2.91 & 5.24 & $+5$ & $+2$ & $+29$ & $+30$\\
  &     & LiH fit & 2.90 & 4.80 & 0 & $-1$ & 0 & $-17$\\\hline
5 & 1589 & None & --- & --- & $+404$ & $+6$ & $+311$ & $+717$\\
  & ($-13$) & Atomic & 1.67 & 1.75 & $-1$ & $-1$ & $+86$ & $+73$\\
  &      & LiH fit & 1.65 & 2.40 & 0 & $-2$ & 0 & $-13$
\end{tabular}
\end{ruledtabular}
\end{table}

In the $q=3$ basis of only 498 functions, fitting the core and
bond pairs reduces the magnitude of the error in each opposite-spin
core--bond pair energy from 60 to $8\,\uHa$. In all three
bases the LiH fit gives a total energy 13--17\,$\uHa$ below
the value of Tung, Pavanello and Adamowicz.\cite{Tung2011LiH}
The $q=3$ basis has only 26 gausslets on each cubic shell, and in
Sec.~\ref{sec:discussion} we discuss why such a small basis can do so well.

We also applied the atomic approximation directly in the three
smaller bases. It does nearly as well as the LiH fit for
the core and core--bond pairs. Most of its error is in the bond,
for which neither atom has a comparable pair. The total energy is
30--172\,$\uHa$ too high, almost entirely because we omit the
constant $C$, which would supply the missing pair energy. As a
check we used the reference pair
energies of LiH to calculate $C$ for the interaction fitted to the
atoms. Adding this $C$ brings the total energy within about
$2\,\uHa$ of the LiH fit in all three bases.

At $q=3$ we also fitted a single $\lambda$ to the sum of all
four opposite-spin pair energies of LiH. The resulting
$\lambda=3.08$ is too large for the core, where the pair energy
is about $1\,\mathrm{mHa}$ too low, and too small for the bond,
where it is about $1\,\mathrm{mHa}$ too high. Since we fitted the
sum these two errors nearly cancel, and the total energy is
$16\,\uHa$ too low, just as it is with the LiH fit. We prefer the
LiH fit, which does not rely on such a cancellation.

For the binding energy
\begin{equation}
 B(R)=E_{\rm Li}+E_{\rm H}-E_{\rm LiH}(R)
 \label{eq:lih-binding}
\end{equation}
we take $E_{\rm LiH}$ from the LiH fit and consider two choices
of basis for the Li atom. Here $E_{\rm LiH}$ includes the nuclear
repulsion and $E_{\rm H}=-0.5\,\Ha$. The first choice is a separate
atomic basis. With 834 functions the corrected Li energy is only
$0.14\,\uHa$ too high, so nearly all the error in the binding energy
comes from LiH. Since $E_{\rm LiH}$ is 13--17\,$\uHa$ too low in our
three LiH bases, the binding energy is too large by about the same
amount.

The second choice is counterpoise, in which we calculate Li in the
LiH basis so that the basis set errors in $E_{\rm Li}$ and
$E_{\rm LiH}$ can cancel. In conventional calculations this can
substantially improve binding energies. Here we have already
corrected both energies, so there is much less error left to cancel.
To correct Li in the LiH basis we fit $\lambda$ to its $1s^2$ energy
and include $C$ for its other pairs. At $q=3$ the Li energy is then
$6\,\uHa$ too low. This error cancels part of the one in
$E_{\rm LiH}$, and the error in the binding energy drops from 16 to
$10\,\uHa$.
At $q=4$ and 5 counterpoise makes little difference. The separate
atomic basis has the advantage that one Li calculation suffices for
the whole binding curve, whereas counterpoise requires a new one at
each distance.

\begin{table}[!t]
\caption{\label{tab:binding}Be$_2$ binding energy
$2E_{\rm Be}-E_{{\rm Be}_2}$ in $\uHa$ at $R=4.636$ bohr.
We calculate both Be and Be$_2$ in the dimer basis. We fit
$\lambda_c$ and $\lambda_v$ to Be (atomic approximation) or to
Be$_2$ and Be separately (Be$_2$ fit). Only the Be$_2$ fit
includes $C$. The IEPA column gives the error relative to the CBS pair
energies of Be and the pair energies of Be$_2$ at $q=7$. Positive
errors mean too much binding. The last two columns give the
binding energies themselves (Appendix~\ref{app:uncertainties}).}
\begin{ruledtabular}\begin{tabular}{clrrr}
$q$ & Correction & IEPA error & CCSD(T) & Est. FCI\\\hline
5 & None & $-775$ & 2590 & ---\\
  & Atomic approx. & $-45$ & 3248 & ---\\
  & Additive & 0 & 3365 & ---\\\hline
6 & None & $-166$ & 3026 & 4094\\
  & Atomic approx. & $+44$ & 3202 & 4281\\
  & Be$_2$ fit & 0 & 3161 & 4238\\
  & Additive & 0 & 3193 & 4260\\\hline
\multicolumn{3}{l}{CBS limit} & 3210--3235 & $4279\pm11$
\end{tabular}\end{ruledtabular}
\end{table}

\subsection{\texorpdfstring{Be$_2$}{Be2}}
\label{sec:be2}
In Be$_2$ each atom already has a valence pair much like one in
the molecule. Sums and differences of occupied gerade and
ungerade orbitals give a core and a valence orbital on each
atom. By symmetry we need just two parameters, $\lambda_c$ and
$\lambda_v$. In the atomic approximation we fit them to the
$1s^2$ and $2s^2$ energies of Be.

An interesting test is an opposite-spin pair with one valence
electron on each atom. There is no such pair in the fit. At
$q=5$ the atomic approximation reduces the error in this pair
energy by more than an order of magnitude. Our reference is
the energy of the same pair at $q=7$, also calculated with the
atomic approximation.

For the eight-electron dimer we calculate the binding energy at
CCSD(T) and, at $q=6$, estimate the remaining contribution up to
FCI (Table~\ref{tab:binding}). From the work of
Koput\cite{Koput2026Be2} and Lesiuk \emph{et al.}\cite{Lesiuk2019Be2}
we estimate the CBS limit of the binding energy at $R=4.636$ bohr
to be 3210--3235\,$\uHa$ for CCSD(T) and $4279\pm11\,\uHa$ for FCI
(Appendix~\ref{app:uncertainties}). We use counterpoise.
When we fit $\lambda_c$ and $\lambda_v$ to Be and include $C$, our
estimated FCI energy of the Be atom in the dimer basis is within
a few $\uHa$ of its reference value.

At $q=5$ the uncorrected CCSD(T) binding energy is over
$600\,\uHa$ too small. The atomic approximation brings it
within $38\,\uHa$ of the CBS limit, whereas the additive
correction gives over $100\,\uHa$ too much binding.
The additive correction gives $117\,\uHa$ more binding than
the atomic approximation for two reasons. First, the atomic
approximation omits the constant $C$, and so its IEPA binding
energy is $45\,\uHa$ too small. Second, changing the interaction
reduces the contribution to the binding from correlation beyond
IEPA. The additive correction misses this effect, which accounts
for the other $72\,\uHa$.

At $q=6$ we also fitted $\lambda_c$ and $\lambda_v$ to Be$_2$
itself, following the rules of Sec.~\ref{sec:pairs} with the
reference pair energies from $q=7$. We match the
energies of the four pairs with both electrons in the same orbital,
and the constant $C$ supplies what is still missing from all the
other pairs. We treat the Be atom in the same way, with its own
$\lambda$'s and its own $C$. The IEPA binding energy then equals its
reference value by construction. The CCSD(T) binding energy is about
$40\,\uHa$ smaller than in the atomic approximation. This difference
comes from IEPA, where the atomic approximation gives $44\,\uHa$ too
much binding.

Excitations beyond CCSD(T) are essential for binding Be$_2$
accurately. At $q=6$ they add about $1070\,\uHa$ to the
binding energy with or without the correction. Yet correcting
the interaction has nearly the same effect in FCI as in CCSD(T).
The atomic approximation increases the binding by $176\,\uHa$ in
CCSD(T) and by $187\,\uHa$ in our estimate of FCI. In the atomic
approximation the estimated FCI binding energy agrees with the CBS
limit to within about $15\,\uHa$, the uncertainty in the
comparison. Some of this agreement comes from a cancellation of
errors, since the IEPA binding energy is $44\,\uHa$ too large. The
additive correction and the Be$_2$ fit reproduce the reference IEPA
binding energy by construction, but in FCI they give 19 and
$41\,\uHa$ too little binding, respectively. Both errors are less
than 1\% of the binding energy.

As we did for LiH, we can check how much depends on where the
$\lambda$'s come from. We keep the interactions fitted to Be and add
the constant $C$ for both Be$_2$ and Be, calculated from their
reference pair energies. At $q=6$ the binding energy is then
$3158\,\uHa$ in CCSD(T) and $4237\,\uHa$ in our estimate of FCI, each
within $3\,\uHa$ of the Be$_2$ fit.

\section{Summary and discussion}
\label{sec:discussion}
In this paper we have developed a simple electron--electron cusp
correction for gausslet bases, which we call the on-site pair
correction (OSPC). We change only one number per
gausslet, the on-site repulsion $V_{ii}$. Double occupancy of a
gausslet tells us that two electrons are close together on just
the scale we have difficulty resolving. Qiu and White used the
double occupancies to correct the energy.\cite{QiuWhite2021}
Here we use the local resolution of the basis to estimate how
the correction varies from site to site, following the cusp
analysis of Scemama and Savin.\cite{ScemamaSavin2026Cusp} We
determine its magnitude by matching pair correlation energies
to those obtained in separate IEPA calculations in large bases.

As an approximation to the total energy IEPA can be quite poor.
But even in correlating just two electrons we have to describe
how they avoid one another at short distances. Thus IEPA is
sensitive to the completeness of the basis in much the same
way as FCI. Most of the error in treating pairs independently
cancels when we take the difference between the two bases.

Our approach thus separates the two main difficulties
in calculating accurate fully correlated energies of
atoms and molecules. We need a large basis to describe
how two electrons avoid one another at short distances,
and we have to correlate all the electrons. Much of the
expense of an accurate calculation comes from trying to
do both at once. Here we use our largest basis to
correlate just two electrons at a time and a much
smaller one to correlate all the electrons.

We have made use of much the same idea in estimating
FCI energies.\cite{White2026GaussletSolvers} The
difference between FCI and CCSDT often converges in
a much smaller orbital space than either energy alone.
Thus we can do FCI in a small space, CCSDT in a larger
one, and now IEPA in a much larger one still. Irmler,
Gallo and Gr\"uneis have similarly used second-order
pair energies to correct the basis set error in
CCSD.\cite{Irmler2021Pair}

It is interesting to compare our final energy for Ne
with the two energies we started with. Relative to
the variational energy of Jiang \emph{et al.},%
\cite{Jiang2025LAVA} the complete-basis IEPA energy is
about $34\,\mathrm{mHa}$ too low and our estimate of
the FCI energy in the uncorrected 841-function basis
is $3.6\,\mathrm{mHa}$ too high. With the corrected
interaction in the same basis we are only $31\,\uHa$
too high. Thus we obtain an energy two to three orders
of magnitude more accurate than either of the starting
energies.

For atomic total energies what matters most is the sum of the
pair energies. In our largest basis for Ne, simply adding the
missing IEPA energy gives an energy only $0.05\,\mathrm{mHa}$ below
that obtained by changing the interaction (Table~\ref{tab:atomerrors}).
The two procedures also give nearly the same binding energy for
LiH. In Be$_2$ changing the interaction gave a clearly better
CCSD(T) binding energy in the smaller of our two bases.

Our main reason for changing the Hamiltonian is the effect on
the wavefunction. A configuration with two electrons in the same
bonding orbital has more to gain from improving the short-range
correlation than one with the electrons on different atoms.
Reducing the on-site repulsion allows the two configurations to
mix in more nearly the right proportions. Where we reduce the
repulsion then matters. In LiH, fitting only the sum of the
opposite-spin pair energies gives too large a correction in
the core and too small a correction in the bond. Thus we favor
a separate $\lambda$ for each core and each bond, grouping
orbitals that occupy much the same region as in an open atomic
shell.

For large molecules it may be considerably cheaper to fit the
interaction in the molecular basis using tabulated atomic pair
energies. In Be$_2$ this atomic approximation brought the
CCSD(T) binding energy within $40\,\uHa$ of the CBS limit in
both bases. Even in LiH it recovered 88--98\% of the
energy missing from the sum over all pairs.

Much of our effort here has gone into obtaining
microhartree accuracy for small systems. The first-row
atoms provide a stringent test of the method. Our
energies for N through Ne are competitive with the best
available, including those obtained by Jiang \emph{et al.}\
using neural network wavefunctions.\cite{Jiang2025LAVA}
But for applications to larger molecules, perhaps the
most encouraging result is that for every atom from
Li through Ne we obtained
a better energy with about 200 functions and OSPC
than with about 850 functions without it.
Once we have determined the correction, changing the
$V_{ii}$ costs essentially nothing in a coupled cluster
or DMRG calculation.

The ability to do anything useful with only three gausslets along each edge of a cubic shell, as in our $q=3$ basis for LiH, deserves comment. When White and Lindsey introduced nested gausslets, they used between 5 and 11 functions along each edge.\cite{WhiteLindsey2023} They treated each face of a shell separately from its edges and corners, so three functions along an edge would have left just one for an entire face, enough to represent only a constant. Since then three developments have made much smaller bases useful. First, projected $q$-shells\cite{WhitePQS2026} treat each shell as a whole, so that $q=3$ nominally suffices to represent any quadratic function. Treating the faces separately required five functions along each edge to do the same. Second, screening the Hartree interaction and matching a reference HF calculation\cite{White2026Screening} remove the HF error, which for LiH would otherwise have a magnitude of $2\,\mathrm{mHa}$ at $q=3$ and $7\,\mathrm{mHa}$ at $q=4$. Third, OSPC makes up for the missing IEPA energy, which is responsible for almost all of the $6.6\,\mathrm{mHa}$ error that remains in LiH at $q=3$.

All we then need from the small basis is the correlation energy beyond IEPA. In LiH this energy is only about $0.3\,\mathrm{mHa}$, and it changes by less than $10\,\uHa$ between $q=3$ and 5. With accurate pair energies from a larger basis, just 498 functions give the total energy of LiH to within about $16\,\uHa$. White and Lindsey needed at least seven functions along each edge to reach similar accuracy even for H$_2$. We would not expect $q=3$ to be enough for every molecule. In Be$_2$ the contribution of correlation beyond IEPA to the CCSD(T) binding energy still differs by more than $100\,\uHa$ between our two bases, with $q=5$ and 6.

As a bond breaks it may be clear which four or six electrons
to correlate together, yet quite arbitrary which two to unfreeze.
To resolve the cusp we may still need to let only two electrons
at a time explore the finer details of the basis. We could allow
all configurations within a set of valence orbitals, including
bonding and antibonding orbitals, and at most two electrons in
the remaining virtual space as a whole. In both bases we would
then replace the IEPA sum for the group by the correlation
energy of all four or six electrons. Unlike the pair sum, this
energy is independent of rotations among the occupied valence
orbitals (Appendix~\ref{app:rules}). Since the other electrons could
readjust as two approach one another, we would generally expect
a more accurate correction. Even with this restriction the
calculation in the larger basis would be more expensive than
IEPA, and in this paper we have used only pair energies.

It would be particularly interesting to fit the
interaction on a small molecular fragment near
equilibrium and then follow a bond all the way to
dissociation. If the spacing of the gausslets around each
nucleus stays the same, we can hold the fitted parameters
$\lambda_a$ fixed. The correction to the energy still varies
as the double occupancies change. As the bond breaks it may become
much harder to describe the correlation between
electrons on different atoms. But the electrons near
either nucleus still avoid one another in much the same
way, so the same small basis should serve at every
distance. We could then put nearly all of the effort into
the strong correlation itself.

\begin{acknowledgments}
The author thanks Xuelan Wen for the unrounded energies
and individual network results for N, O and F. The U.S.
National Science Foundation supported this work under
Grant No.~DMR-2412638. The Research Cyberinfrastructure
Center at UC Irvine provided computing and storage on HPC3.
The author thanks OpenAI for research access to Codex
and Anthropic for discounted research access to Claude.
\end{acknowledgments}

\section*{Author Declarations}
\noindent\textit{Conflict of Interest.} The author has no
conflicts to disclose.

\smallskip
\noindent\textit{Author Contributions.} Steven R. White
contributed conceptualization, methodology, formal analysis,
supervision, funding acquisition, and writing (review and editing).

\section*{Data Availability}
The data supporting the figures and tables are available
from the author upon reasonable request, as are the programs that
built the bases used here and fitted the corrections. These programs
use the gausslet library \texttt{GaussletBases.jl}, which is openly
available.\cite{GaussletBasesJL}

\appendix
\section{Basis parameters}
\label{app:bases}
In this appendix we give the parameters that define our bases. For both atoms and molecules we place the gausslets one unit apart in a mapped coordinate $u$, giving a local spacing $1/u'(x)$ along $x$. All lengths are in bohr.

\subsection{Atoms}
On shell $j$ we multiply the radial function
$\chi_j(r)/r$ by each of $N_{\rm sph}^{(j)}$ angular
gausslets.\cite{White2026AngularGausslets,White2026AngularMoments}
For the radial gausslets we use $s=0.50$, $a=3.2/Z$
and $T=10$ in the map
\begin{equation}
 u(r)=\frac{1}{s}\sinh^{-1}(r/a)+r/T ,
 \label{eq:radmap}
\end{equation}
which gives a spacing close to $as=1.6/Z$ at the nucleus. We use the standard half-line construction of Ref.~\onlinecite{White2026RadialGausslets}. It combines the G10 gausslets centered at $u=k$ and $u=-k$ into odd and even functions, keeps the even functions only for $k\le6$ and adds two narrow functions near the nucleus. A nominal outer radius of 15 gives 16 shells for Li and Be, 17 for B through N and 18 for O through Ne.

Two of our four sets of atomic bases have 12 or 24 angular functions on every shell. In the other two the number depends on the shell. In 12/24/12 the three innermost and the four outermost shells have 12 functions and all the others have 24. In 12/32/72 a shell centered at $r$ has
\begin{equation}
 N_{\rm sph}(r)=
 \begin{cases}
 12 & r\le 0.06,\\
 32 & 0.06<r\le 0.18,\\
 72 & 0.18<r\le 3.5,\\
 32 & r>3.5 .
 \end{cases}
\end{equation}
The angular gausslets on a shell are centered at a set of points on
the sphere. The sets of 12 and 32 points have icosahedral symmetry. The
sets of 24 and 72 points are those of McLaren.\cite{McLaren1963}
On each shell we apply quadrature alignment,\cite{White2026AngularMoments}
a rotation of the angular gausslets among themselves. Each then acts as
a weighted delta function at its own point, exactly so for spherical
harmonics of low degree, with the weights of the corresponding
quadrature rule.

For the residual functions of Sec.~\ref{sec:basis} we
take the $1s$ and $2s$ radial orbitals from a finer HF
calculation, averaging the two spins after choosing
signs for positive overlap. For B through Ne we also
take the $2p$ radial orbital of the up-spin electrons with all three
real $p$ harmonics. The $2s$ orbital of Li also comes from the
up-spin electrons. Projecting out the gausslet components of these
orbitals and orthonormalizing thus adds two functions for Li and Be
and five for B through Ne, except in the smallest Ne basis, which has
none. In $V_{ij}$ a residual function is represented by its density.

The atomic total energies in Sec.~\ref{sec:atoms}, the pair
errors in Fig.~\ref{fig:pairs} and the parameters in
Table~\ref{tab:strengths} use the individual HF occupations
of each gausslet as weights for $\lambda_c$ and $\lambda_v$,
without the shell average of Eq.~\eqref{eq:pairrule}.

\begin{table}[!htbp]
\caption{\label{tab:strengths}Fitted parameters in the 12/32/72
bases. With a single $\lambda$ for the whole atom we fit the sum of all
the opposite-spin pair energies. With $\lambda_c$ and $\lambda_v$ we fit
both this sum and the $1s^2$ pair energy.}
\begin{ruledtabular}
\begin{tabular}{lrrrr}
 & $N$ & $\lambda$ & $\lambda_c$ & $\lambda_v$\\\hline
Li & 834 & 0.735 & 0.729 & 1.143\\
Be & 834 & 0.773 & 0.756 & 0.833\\
B  & 869 & 0.865 & 0.780 & 0.970\\
C  & 869 & 0.887 & 0.782 & 0.951\\
N  & 829 & 0.892 & 0.823 & 0.926\\
O  & 881 & 0.916 & 0.892 & 0.923\\
F  & 881 & 0.909 & 0.893 & 0.912\\
Ne & 841 & 0.899 & 0.875 & 0.903
\end{tabular}
\end{ruledtabular}
\end{table}

The fitted parameters in Table~\ref{tab:strengths} are close to one, the value for which $d_i$ is just the estimate $b_i$ of Sec.~\ref{sec:operator}. In the Cartesian bases we use for molecules they can be considerably larger (Table~\ref{tab:lih}).

\subsection{Diatomics}
We place the nuclei at $z_1=-R/2$ and $z_2=R/2$, where $R$ is the bond length, with Li first in LiH. Table~\ref{tab:molgrid} gives the spacing $d_A$ we choose along the bond axis at nucleus $A$, which has charge $Z_A$. For a single nucleus we would use a map like Eq.~\eqref{eq:radmap} with parameters
$a_A=\sqrt{d_A/Z_A}$
and $s_A=\sqrt{Z_A d_A}$. Since both nuclei contribute
to the grid density we replace $1/s_A$ by coefficients
$\beta_A$ determined by the two linear conditions
$u'(z_A)=1/d_A$, with
\begin{equation}
 u(z)=\frac{z}{10}+\sum_{A=1}^2 \beta_A
 \sinh^{-1}\!\left(\frac{z-z_A}{a_A}\right).
\end{equation}
On each transverse axis we use a single term centered at zero, with the
parameters of the first nucleus and $\beta_1=a_1(1/d_1-1/10)$. Thus in
LiH the transverse
spacing at H is one third of the axial spacing.

\begin{table}[!tp]
\caption{\label{tab:molgrid}Cartesian bases. The axial
spacings for LiH are $d_A=1.2/[Z_A(q-1)]$ at nucleus
$A$. For Be$_2$ we give the common spacing $d$ in bohr.
$N$ includes the residual Gaussians, 41 or 42 for LiH and 50 for
Be$_2$.}
\begin{ruledtabular}
\begin{tabular}{cr@{\qquad}ccr}
\multicolumn{2}{c}{LiH}&\multicolumn{3}{c}{Be$_2$}\\
$q$ & $N$ & $q$ & $d$ & $N$\\\hline
3 & 498 & 5 & 0.075 & 1855\\
4 & 927 & 6 & 0.050 & 3620\\
5 & 1589 & 7 & 0.050 & 4847\\
7 & 4434 & 7 & 0.075 & 3679\\
8 & 6473 & & &
\end{tabular}
\end{ruledtabular}
\end{table}

We construct projected $q$-shells\cite{WhitePQS2026} from the mapped G10 product grid in a box extending 20 bohr from the nuclei in every direction. We keep the gausslets whose position expectation values lie within this distance of either nucleus.
The residual Gaussians come from the contracted $s$ and
$p$ functions of cc-pV5Z for Li and cc-pV6Z for H and Be. In
$V_{ij}$ we replace the density of each one by a Gaussian with the
same center and widths.\cite{QiuWhite2021} We leave out combinations
with an overlap eigenvalue below $10^{-8}$ after the projection, which
removes one function of LiH at $q=7$ and 8.

\section{Matching the Hartree--Fock reference}
\label{app:reference}
The one-electron operator $\hat X$ and the constant $C_{\rm HF}$ of Sec.~\ref{sec:basis} give the finite basis the HF energy of the complete basis. In this appendix we describe how we obtain them. We choose $\hat X$ to match the action of the reference Fock operator on the occupied orbitals\cite{White2026Screening} and then adjust the energy with $C_{\rm HF}$. We use the same HF determinant $\Phi$ and basis for the pair and many-electron calculations, retaining the chosen UHF state for open shells (Appendix~\ref{app:cbs}).

For molecules we first screen the Hartree interaction using a
sum of spherical neutral-atom HF densities. We fit the densities
and their potentials separately with Gaussians and use the
integral diagonal approximation only for deviations from this
reference density.\cite{White2026Screening} In a counterpoise
calculation only the real atom contributes to the reference density.
For the remaining correction we project the action of the Fock
operator on each occupied orbital from a conventional Gaussian
HF calculation into the gausslet basis.
For LiH and Li we used uncontracted cc-pV5Z for Li and cc-pV6Z for H, and for Be$_2$ uncontracted cc-pV6Z, each with one extra diffuse exponent per angular momentum. For H$^-$ we used 43 even-tempered $s$ functions. For the Be atom we instead added the diffuse functions to contracted cc-pV6Z and embedded the occupied orbitals in the dimer basis for counterpoise.

For Li in the LiH basis we use the same $X$ for both spins, fitted
by least squares to the action of the Fock operators on the occupied
orbitals of both.

In the atomic bases we average $X$ over spin and retain the
rotationally invariant part of each block between shells
$a$ and $b$. Let $X^{\rm sp}_{ab}$ be the spin average
and $B_{a\ell}$ the matrix of real harmonics on shell
$a$, which may consist of gausslets or residual functions.
We use
\begin{equation}
 X_{ab}=\sum_{\ell\in\mathcal L_{ab}}
 \frac{\operatorname{tr}(B_{a\ell}^{T}X^{\rm sp}_{ab}B_{b\ell})}{2\ell+1}
 B_{a\ell}B_{b\ell}^{T},
 \label{eq:x-proj}
\end{equation}
where $\mathcal L_{ab}$ includes only complete multiplets
with $\ell=0,1,2$ represented on both shells. This
projection can leave a small mismatch in the fields.

The Hamiltonian before matching is $\hat H_{\rm fin}=\hat h+\hat V$, where
$\hat h$ contains the kinetic energy and the attraction to the nuclei. For
molecules it also contains the nuclear repulsion and the one-electron and
constant terms from the screening. We fix $X$ and then set
\begin{align}
 C_{\rm HF}&=E_{\rm HF}^{\rm ref}
 -\langle\Phi|\hat H_{\rm fin}+\hat X|\Phi\rangle,
 \label{eq:hf-shift}\\
 \hat H_0&=\hat H_{\rm fin}+\hat X+C_{\rm HF} .
 \label{eq:h0}
\end{align}
Thus $\Phi$ has the complete-basis HF energy for the
chosen state. We hold $X$ and $C_{\rm HF}$ fixed as
we vary the on-site repulsions. The molecular energies
include the small shift from the finite Gaussian HF energy to
the HF limit, $-11\,\uHa$ in LiH.

The constant $C_{\rm HF}$ is not always small. In the 12/32/72 bases, for example, it is $0.25\,\mathrm{mHa}$ for C and $1.0\,\mathrm{mHa}$ for Ne. The total energies in Ref.~\onlinecite{White2026GaussletSolvers} do not include it, but it cancels in the energy increments we take from that work.

\section{Energy increments and uncertainties}
\label{app:uncertainties}
In this appendix we describe how we estimate the FCI energy in each basis, starting from coupled cluster, and discuss the uncertainties. We treat the atoms first and then LiH and Be$_2$, for which we also give details of the fits and of the reference energies.

\subsection{Atoms}
For each atom we add two increments to the full-basis CCSD(T) energy,
CCSDT minus CCSD(T) and FCI minus CCSDT
(Table~\ref{tab:increments}). In the 12/32/72 bases we use
the triples increment for $\hat H_0$ and the estimate beyond
CCSDT described below for both $E_W$ and $E_{\rm add}$. Their
difference in Table~\ref{tab:absolute} thus comes entirely
from CCSD(T).

\begin{table}[!tp]
\caption{\label{tab:increments}Increments in $\uHa$ added
to CCSD(T) in Table~\ref{tab:atomerrors}. The first four
columns give CCSDT minus CCSD(T) for the four sets of bases, labeled
by the number of angular functions per shell. For C through Ne the
values for 24 are those for 12/24/12. In the 12/32/72 column the
N through Ne values are estimates. The last column gives the estimated FCI
minus CCSDT for 12/32/72.}
\begin{ruledtabular}
\small
\setlength{\tabcolsep}{2pt}
\begin{tabular}{lrrrrr}
 &\multicolumn{4}{c}{Iterated triples}&Beyond\\
 & 12 & 12/24/12 & 24 & 12/32/72 & CCSDT\\\hline
Li & $-4.6$ & $-4.5$ & $-4.5$ & $-4.4$ & 0\\
Be & $-23.4$ & $-21.0$ & $-21.0$ & $-19.0$ & $-6.5$\\
B & $-460.6$ & $-409.4$ & $-410.3$ & $-391.5$ & $-16.6$\\
C & $-487.0$ & $-448.8$ & $-448.8$ & $-420.6$ & $-66$\\
N & $-338.8$ & $-308.0$ & $-308.0$ & $-283$ & $-73$\\
O & $-324.1$ & $-289.9$ & $-289.9$ & $-270$ & $-95$\\
F & $-193.3$ & $-147.0$ & $-147.0$ & $-121$ & $-111$\\
Ne & $+36$ & $+82.2$ & $+82.2$ & $+117$ & $-112$
\end{tabular}
\end{ruledtabular}
\end{table}

\emph{Iterated triples.} For Li through C we calculated
$\Delta_{\rm T}=E_{\rm CCSDT}-E_{\rm CCSD(T)}$ in the full
12/32/72 basis. For N through Ne we extrapolate from $K$ orbitals
to the full basis of $N$ orbitals using the perturbative triples
energy $E_{\rm (T)}=E_{\rm CCSD(T)}-E_{\rm CCSD}$, which we know
in both spaces. As we add orbitals beyond $K$, $E_{\rm (T)}$
falls and $\Delta_{\rm T}$ rises. We take the changes to be
proportional,
\begin{equation}
 \Delta_{\rm T}(N)\simeq\Delta_{\rm T}(K)
 +r\,[E_{\rm (T)}(K)-E_{\rm (T)}(N)] .
 \label{eq:app-extrap}
\end{equation}
Here $r$ is the rise in $\Delta_{\rm T}$ divided by the fall in
$E_{\rm (T)}$.

We tested this extrapolation for C through Ne in the 12/24/12 bases, where we have full-basis CCSDT results. Taking $r$ from two smaller orbital spaces underestimates $\Delta_{\rm T}(N)$ in all five atoms, by up to $9.5\,\uHa$. Using the same value for all five atoms, $r=0.23$ (obtained below for Ne), already does better, with errors of at most $3\,\uHa$.

For N, O and F we therefore take $r$ from the full calculations in the 12/24/12 bases, done with the two-parameter correction. There the changes from $K\simeq100$ orbitals to the full basis give $r=0.28$, 0.21 and 0.20, respectively. We use these values to extrapolate from the same $K$ to the full 12/32/72 bases for $\hat H_0$. In F, for example, the extrapolation adds $46\,\uHa$ to an increment of $-167\,\uHa$. For Ne we went to 212 orbitals and use the mean of two extrapolations. In one we take $r=0.23$ from the changes between 143 and 212 orbitals in the 12/32/72 basis. In the other we take $r=0.25$ from the changes between about 200 orbitals and the full basis in a calculation with 32 angular functions on every shell.

In the three smaller sets of bases we calculated the triples increments with the two-parameter correction, except in the smallest bases for N through Ne. There we used the correction with a single $\lambda$ for N, O and F, and for Ne the uncorrected Hamiltonian of Ref.~\onlinecite{White2026GaussletSolvers}. With 24 functions on every shell we calculated the increments for C through Ne in only part of the basis. They agree to within $1\,\uHa$ with those for 12/24/12 in nearly the same number of orbitals. We therefore use the full-basis 12/24/12 values in both sets of bases.

\emph{Beyond CCSDT.} The second increment is FCI minus CCSDT. For Li, CCSDT is exact. For Be and B we use direct FCI in up to 91 and 52 orbitals, respectively. For B we then extrapolate linearly in $1/K$ from three orbital spaces to the full basis. Omitting the smallest of the three changes the estimates by at most $1.4\,\uHa$. For both atoms the increments in the three smaller sets of bases are within $0.5\,\uHa$ of those for 12/32/72 in Table~\ref{tab:increments}.

For C and Ne we use the SHCI estimates of Ref.~\onlinecite{White2026GaussletSolvers}, extrapolated in $1/K$ to the full basis. The estimate for C agrees to $0.3\,\uHa$ with one from a DMRG calculation using block2.\cite{Zhai2023Block2} The estimate for Ne is for the smallest basis and the Hamiltonian without $\hat X$ or residual functions. It agrees with a less precise estimate from DMRG in the full basis using ITensor.\cite{Fishman2022ITensor} As a check we also used SHCI in 94 orbitals of $\hat H_0$ in the 12/32/72 basis, and the result differs by only $0.2\,\uHa$. For N, O and F we use SHCI at the same $K$ as for the triples extrapolation. For C through Ne we use one estimate per atom in all four bases of Table~\ref{tab:atomerrors}.

\begin{table}[!htbp]
\caption{\label{tab:sensitivity}Sources of uncertainty in
the 12/32/72 total energies, in $\uHa$. The first column gives the
uncertainty in the sum of the reference pair energies
(Table~\ref{tab:cbssums}). The second
gives the range of plausible values for the triples increment
$\Delta_{\rm T}$, which for C we calculated in the full basis. The last
column refers to FCI minus CCSDT. For N, O and F it gives the change
when we increased the number of orbitals from 60--70 to about 100, and
for C and Ne the estimated uncertainty in the extrapolation.}
\begin{ruledtabular}
\begin{tabular}{lrrr}
 & Pairs & $\Delta_{\rm T}$ & Beyond CCSDT\\\hline
C & 2 & full & 4\\
N & 2 & $-286$ to $-279$ & 4\\
O & 6 & $-278$ to $-261$ & 9\\
F & 13 & $-133$ to $-108$ & 12\\
Ne & 12 & $+115$ to $+119$ & 9
\end{tabular}
\end{ruledtabular}
\end{table}

\emph{Uncertainties.} Table~\ref{tab:sensitivity} lists the main uncertainties for C through Ne. For the ranges of $\Delta_{\rm T}$ in N, O and F we varied $r$ in Eq.~\eqref{eq:app-extrap}, by up to 15\% for N and 30\% for O and F, to allow for changes with basis and Hamiltonian. Beyond CCSDT the uncertainty for F grows to about $19\,\uHa$ when we also allow for the extrapolation of the SHCI energies and the omitted orbitals.

For Ne the uncertainty beyond CCSDT combines the sensitivity of the SHCI fits in each orbital space with that of the subsequent extrapolation in orbital number. In the SHCI fits we use the points closest to zero perturbative correction. With the wider ranges of points tested in Ref.~\onlinecite{White2026GaussletSolvers} the SHCI fits alone would contribute $21\,\uHa$.
The uncertainty in transferring increments between
Hamiltonians is less well known. Both of our energy
estimates in Table~\ref{tab:absolute} use the same
increments, so an error in an increment shifts both by the same amount.

In B the largest uncertainties are in the pair sum, about $3\,\uHa$, and in using the triples increment of $\hat H_0$ for the corrected Hamiltonian. With this increment the total energy is $5.0\,\uHa$ above the reference. We also calculated the increment with an earlier form of the correction, which had a single $\lambda$ and a different $b_i$. Using that value would reduce the error to $3.2\,\uHa$. These two results give the range of 3--5\,$\uHa$ quoted in the Introduction. In C the earlier correction lowers the triples increment by a similar amount, $2.3\,\uHa$.

\emph{Refining the F basis.} We tested two larger bases for F at CCSD(T), refitting $\lambda_c$ and $\lambda_v$ in each to the same pair energies. In the first we reduced $s$ in Eq.~\eqref{eq:radmap} from 0.50 to 0.40, keeping the spacing at the nucleus fixed, which makes the radial spacing finer everywhere else. We gave the resulting changes in the energy in Sec.~\ref{sec:atoms}. In the second we kept the original $s$ and replaced the 72-point set of angular gausslets by an icosahedral set of 92 points. This lowered the energy by $188\,\uHa$ without the correction but by only $3\,\uHa$ with it.

\emph{Reference energies.} The reference energies for N, O and F in
Fig.~\ref{fig:overview} come from Jiang \emph{et al.},\cite{Jiang2025LAVA}
who extrapolated the energies of seven neural networks to zero variance
with a linear fit. To see how much the result depends on the fit, we
repeated the extrapolation with a linear fit to the largest
three, four or five networks and with a quadratic fit to all
seven. The largest resulting shifts in the energy were 5, 24 and $12\,\uHa$ for N, O and F, respectively. We use these shifts for the gray bars in Fig.~\ref{fig:overview}. They measure only the sensitivity to the fit. The energy of each network also has a statistical error, which the bars do not include.
\subsection{LiH}
We calculated the reference pair energies for LiH in Table~\ref{tab:molrefs} at $q=7$, correcting the interaction with the atomic approximation (Sec.~\ref{sec:molecules}). These two-electron calculations took less than two hours in all on a desktop computer. Increasing $q$ to 8 lowers the bond pair energy by only about $2\,\uHa$. The way we correct the interaction matters somewhat more. At either $q$ the bond pair energy would be about $8\,\uHa$ higher if we used the $\lambda$ of Li on every gausslet.

In the LiH fit the constant $C$ of Eq.~\eqref{eq:pairconst} is $-20\,\uHa$ at $q=3$ and less than $10\,\uHa$ in magnitude at $q=4$ and 5. When we fit a single $\lambda$ to the opposite-spin sum for LiH, $C$ contains only the parallel-spin part $C_{\rm SS}$.

In the LiH fit $V_{ii}+d_i$ is negative on some gausslets more than 6 bohr from the nuclei. At $q=3$ and 4 the attraction is strong enough to bind two electrons there without any nucleus. Setting the negative values to zero changes the total energy by less than $0.01\,\uHa$. In Be$_2$ negative values occur at $q=5$ but not at $q=6$, and in the atomic bases they do not occur. The core and bond pairs of LiH themselves are nearly the same with and without the correction. The squared overlap of the two wavefunctions is at least 0.9998.

To fit the H parameter in the atomic approximation we match the
HF reference for H$^-$ in the LiH basis, just as we do for the
other atoms (Appendix~\ref{app:reference}), and use the reference
correlation energy
$-39.821\,\mathrm{mHa}$.\cite{FrolovSmith2003,Lehtola2019HF}

For the total energies we again add an increment to a calculation in the full basis. At $q=3$ we use CCSDT and add the quadruples contribution in 120 natural orbitals. At $q=4$ and 5 we use CCSD(T) and add FCI minus CCSD(T) in 120 orbitals, calculated separately for each Hamiltonian. We estimate an uncertainty of 1--2\,$\uHa$ in this increment. At $q=5$ we calculate (T) in 900 or more orbitals. The reference total energy in Table~\ref{tab:lih} has an uncertainty of $1.4\,\uHa$.

\subsection{\texorpdfstring{Be$_2$}{Be2}}
Here we describe the calculations behind the binding energies in Table~\ref{tab:binding}.

\suppressfloats[t]
\begin{table}[t]
\caption{\label{tab:molrefs}Reference pair energies in $\uHa$ for LiH at $R=3.015$ bohr and Be$_2$ at $R=4.636$ bohr, calculated at $q=7$. Each energy is that of one pair, and $n$ is the number of such pairs.}
\begin{ruledtabular}
\begin{tabular}{lcrcr}
 & \multicolumn{2}{c}{Opposite spin} & \multicolumn{2}{c}{Parallel spin}\\
 & $n$ & Energy & $n$ & Energy\\\hline
LiH & & & & \\
\quad Core & 1 & $-42782.8$ & & \\
\quad Bond & 1 & $-37282.4$ & & \\
\quad Core--bond & 2 & $-1150.2$ & 2 & $-561.4$\\\hline
Be$_2$, same atom & & & & \\
\quad Core & 2 & $-42691.4$ & & \\
\quad Valence & 2 & $-41726.4$ & & \\
\quad Core--valence & 4 & $-2174.4$ & 4 & $-827.4$\\
Be$_2$, different atoms & & & & \\
\quad Core--core & 2 & $-0.3$ & 2 & $-0.3$\\
\quad Core--valence & 4 & $-113.5$ & 4 & $-90.0$\\
\quad Valence--valence & 2 & $-10751.3$ & 2 & $-4894.2$
\end{tabular}
\end{ruledtabular}
\end{table}

\emph{Bases and fits.} We calculate the reference pair energies in Table~\ref{tab:molrefs} at $q=7$ with $d=0.050$ (Table~\ref{tab:molgrid}), correcting the interaction with the atomic approximation. These energies still depend somewhat on the basis. With $d=0.075$ the pair contribution to the binding energy would be about $12\,\uHa$ larger.

Fitting to Be gives $(\lambda_c,\lambda_v)=(1.52,3.60)$ at $q=5$ and $(1.21,2.45)$ at $q=6$. In applying these parameters to Be$_2$ we weighted them by the core and valence occupations of the dimer. Using the neutral atoms as in Eq.~\eqref{eq:atomrule}, as we do at $q=7$, changes the dimer pair sum by $1\,\uHa$ or less.

Fitting to Be$_2$ itself, we match the pair energies of its four doubly occupied localized orbitals [Eq.~\eqref{eq:groupfit}]. At $q=6$ this lowers $\lambda_v$ to 2.23 and hardly changes $\lambda_c$. Of the opposite-spin pairs left out of this fit, only the two valence pairs with one electron on each atom have errors of more than $1\,\uHa$. The energy of each is $11\,\uHa$ too low, compared with $68\,\uHa$ too high for the uncorrected Hamiltonian. The constant $C$ of Eq.~\eqref{eq:pairconst} is less than $10\,\uHa$ in magnitude for both Be$_2$ and Be.

As a test on the atom alone, we also estimated the FCI energy of Be in the dimer basis, with $\lambda_c$ and $\lambda_v$ fitted to Be and with $C$. At both $q=5$ and 6 it is $4\,\uHa$ below the reference in Table~\ref{tab:hflimits} when we calculate the iterated triples in 140 orbitals. At $q=6$, extrapolating them to the full basis, as we do below for the binding energy, removes nearly all of this difference.

\emph{Beyond CCSD(T).} To estimate the FCI binding energy at $q=6$ we apply Eq.~\eqref{eq:solver-increment} twice, first for the iterated triples and then for all higher excitations. We calculated CCSDT minus CCSD(T) in up to 200 orbitals and extrapolate its contribution to the binding energy with Eq.~\eqref{eq:app-extrap}. The ratio $r$ increases with the number of orbitals, reaching 0.4 between 140 and 200. For the Be atom the result in the full 12/32/72 basis (Table~\ref{tab:increments}) indicates that $r$ continues to increase. We therefore take $r=0.5$ for the orbitals beyond 200. The iterated triples then contribute 640--660\,$\uHa$, depending on the Hamiltonian.

Nearly all of the contribution beyond CCSDT comes from the quadruples. In the small orbital spaces where we can compare CCSDTQ with FCI, higher excitations add less than $3\,\uHa$ to the binding energy. To reach larger orbital spaces we used a multireference calculation. We treat exactly the ten natural orbitals of Be$_2$ with the largest occupations, which come from the $1s$, $2s$ and $2p$ orbitals, and the corresponding five orbitals of Be. We then excite up to three electrons into the remaining orbitals, while the electrons left behind can be in any state of the orbitals we treat exactly. When four or five electrons are excited we treat two of them as an additional independent pair. In up to 75 orbitals, where we can compare with FCI or CCSDTQ, the binding energies obtained in this way are 5--7\,$\uHa$ too small, and we add $5\,\uHa$ to correct for this. For Be$_2$ in 90 and 200 orbitals we use perturbation theory for the third and fourth excited electrons. In five smaller spaces this gives a total energy 115--118\,$\uHa$ above the full calculation, and we subtract $117\,\uHa$ to correct for it. For Be the contribution beyond CCSDT has converged by 90 orbitals, and we use the same value in 200.

The contribution to the binding energy beyond CCSDT hardly changes between 90 and 200 orbitals. For the full basis we therefore use the results in 200 orbitals, $421\,\uHa$ for the uncorrected Hamiltonian and $414\,\uHa$ for the atomic approximation. For the Be$_2$ fit we did not repeat this calculation but interpolated between these values, linearly in the contribution of (T). We calculated (T) itself with about 1200 virtual orbitals, at both $q=5$ and 6. At $q=6$ the last 400 of these raise the binding energy by 4--5\,$\uHa$ for each of the three Hamiltonians, and in the FCI estimates we add another $5\,\uHa$ for the orbitals left out.

As a check we extended the multireference calculation to the full basis. Beyond 200 orbitals we excited only one or two electrons and extrapolated the effect of exciting more from the smaller spaces, and beyond 800 we used scaled second-order energies. The resulting binding energies for the uncorrected Hamiltonian and the atomic approximation are 8 and $5\,\uHa$ below the values in Table~\ref{tab:binding}, respectively. We estimate an uncertainty of $10\,\uHa$ at fixed basis, nearly all of it common to the three Hamiltonians.

\emph{CBS limits.} For the FCI limit we interpolate the total nonrelativistic Born--Oppenheimer energies of Lesiuk \emph{et al.}\ to our bond length. They combined valence FCI with core corrections through perturbative quadruples.\cite{Lesiuk2019Be2} The uncertainty we give in Table~\ref{tab:binding} is their estimate for the well depth. The calculations of Koput,\cite{Koput2026Be2} interpolated without the relativistic corrections, give a binding energy only $2\,\uHa$ smaller.

For the all-electron CCSD(T) limit we add a valence and a core contribution. Koput's HF and valence correlation energies in the aug-cc-pV10Z basis\cite{Koput2026Be2} give about $2900\,\uHa$ for the first. An inverse-cube extrapolation of the well depths from the 9Z and 10Z bases raises this by about $20\,\uHa$. The core contribution is about $315\,\uHa$ if we interpolate the results of Lesiuk \emph{et al.}\cite{Lesiuk2019Be2} It is about $310\,\uHa$ if we instead subtract their core CCSDT$-$CCSD(T) increment from Koput's core CCSDT contribution. For the lower end of the range in Table~\ref{tab:binding} we add the smaller core contribution to the 10Z result, and for the upper end the larger one to the extrapolated result.

\section{Atomic pair energies in the complete-basis limit}
\label{app:cbs}
In this appendix we list the CBS pair energies of He through Ne, which serve as our references, and describe how we obtained them. The HF energies in Table~\ref{tab:hflimits} set the zero of correlation energy. For the closed shells they agree with those of Cinal.\cite{Cinal2020} The total energies in the last column provide an independent test of the many-electron calculation. For He the difference between the two columns gives the exact pair energy.

The CBS pair energies in Tables~\ref{tab:cbsos} and \ref{tab:cbsss}
depend on the occupied orbitals. In every basis we use
restricted HF for He, Be and Ne and UHF for Li and B through F.
We keep the canonical orbitals for He, Li and Be. From B
through Ne we retain the $1s$ orbitals and localize
the occupied valence orbitals separately for each
spin.\cite{EdmistonRuedenberg1963} In B, C and N the
only down-spin valence orbital is $2s$. We denote by
$h$ the two $sp$ hybrids along $\pm z$ in B and O
and the three $sp^2$ hybrids in the $xy$ plane in C
and F. The four tetrahedral $sp^3$ hybrids $t$ have
spin up in N, O and F and both spins in Ne. We take
$z$ along a fourfold improper rotation axis and use
the same tetrahedron for both spins in Ne. In O and F
we average the energies of inequivalent pairs of a
given type at fixed orientation.

In the UHF determinants all the unpaired electrons have spin up. The singly occupied $p$ orbitals are $p_z$ for B and $p_x,p_y$ for C. In N, O and F all three up-spin $p$ orbitals are occupied. The down-spin $p$ electrons are in $p_z$ for O and in $p_x,p_y$ for F.
Spin polarization lowers the HF energy
by several millihartrees relative to restricted open-shell
values for B through F.

\begin{table}[!htbp]
\caption{\label{tab:hflimits}HF limits used here and
nonrelativistic total energies for infinite nuclear mass,
in Ha. The last column continues in Table~\ref{tab:absolute}
for N through Ne. The open-shell HF limits are numerical
UHF results for the specified states.}
\begin{ruledtabular}
\begin{tabular}{lrr}
 & $E_{\rm HF}^{\rm ref}$ & $E_{\rm ref}$\\\hline
He & $-2.861679996$ & $-2.903724377$\cite{NakashimaNakatsuji2007}\\
Li & $-7.432750921$ & $-7.478060324$\cite{Puchalski2009Li}\\
Be & $-14.573023168$ & $-14.667356508$\cite{Hornyak2019Be}\\
B & $-24.533158458$ & $-24.65386866(13)$\cite{Nasiri2024B}\\
C & $-37.693740387$ & $-37.844901(7)$\cite{Rzhevskii2026C}\\
N & $-54.404548303$ & \\
O & $-74.818980157$ & \\
F & $-99.416306021$ & \\
Ne & $-128.547098109$ &
\end{tabular}
\end{ruledtabular}
\end{table}

For Li through Ne we extrapolate pair energies calculated with the uncorrected interaction. Consider B as an example. Its $1s^2$ pair energy has nearly the same basis dependence as the correlation energy of the two-electron ion B$^{3+}$, for which we know the exact energy.\cite{NakashimaNakatsuji2007} In one extrapolation we therefore take the difference between these two energies, in which most of the basis error cancels, extrapolate it and add back the limit for the ion. For the $h_\uparrow\,2s_\downarrow$ pair the cancellation is less complete, and we compared two extrapolations. In the first we extrapolated in the radial basis and then in the angular basis. In the second we fitted the radial and angular dependence together. Including a basis with $s=0.25$ in Eq.~\eqref{eq:radmap} and 400 angular functions per shell changed the result of each extrapolation by less than $1\,\uHa$ and brought the two results within $0.2\,\uHa$ of each other.

The uncertainties $u_\tau$ reflect sensitivity to the bases
and extrapolations. Since pairs can share errors, we give
the linear sum $\sum_\tau m_\tau u_\tau$ in Table~\ref{tab:cbssums}.
In B most of this sum comes from the two $h_\uparrow\,2s_\downarrow$ pairs.

\begin{table}[!t]
\caption{\label{tab:cbsos}Opposite-spin pair energies and
estimated uncertainties in $\uHa$ per pair. The first orbital
has spin up and the second spin down. Each line gives one type of pair,
labeled $\tau$. The multiplicity $m_\tau$ is the number of equivalent
pairs, counting the spin-reversed pair when it is equivalent. Here and
in Table~\ref{tab:cbsss}, $i\ne j$ and a dagger marks a
mean over inequivalent pairs.}
\footnotesize
\begin{ruledtabular}\begin{tabular}{lccrr}
Atom & Pair & $m_\tau$ & $J_\tau^{\rm CBS}$ & $u_\tau$\\\hline
He & $1s\,1s$ & 1 & $-42044.38$ & ---\\
\noalign{\vskip 2pt}
Li & $1s\,1s$ & 1 & $-42846.98$ & 0.03\\
 & $2s\,1s$ & 1 & $-1822.26$ & 0.01\\
\noalign{\vskip 2pt}
Be & $1s\,1s$ & 1 & $-42674.82$ & 0.05\\
 & $2s\,2s$ & 1 & $-46143.70$ & 0.15\\
 & $1s\,2s$ & 2 & $-2260.85$ & 0.02\\
\noalign{\vskip 2pt}
B & $1s\,1s$ & 1 & $-42653.68$ & 0.03\\
 & $1s\,2s$ & 1 & $-2493.91$ & 0.04\\
 & $h\,1s$ & 2 & $-2092.30$ & 0.08\\
 & $h\,2s$ & 2 & $-38619.32$ & 1.37\\
\noalign{\vskip 2pt}
C & $1s\,1s$ & 1 & $-42467.88$ & 0.03\\
 & $1s\,2s$ & 1 & $-2530.97$ & 0.02\\
 & $h\,1s$ & 3 & $-2180.93$ & 0.04\\
 & $h\,2s$ & 3 & $-30933.73$ & 0.49\\
\noalign{\vskip 2pt}
N & $1s\,1s$ & 1 & $-42173.29$ & 0.03\\
 & $1s\,2s$ & 1 & $-2485.04$ & 0.02\\
 & $t\,1s$ & 4 & $-2276.62$ & 0.03\\
 & $t\,2s$ & 4 & $-23686.15$ & 0.49\\
\noalign{\vskip 2pt}
O & $1s\,1s$ & 1 & $-41855.62$ & 0.03\\
 & $1s\,h$ & 2 & $-2208.67$ & 0.06\\
 & $t\,1s$ & 4 & $-2331.26$ & 0.04\\
 & $t\,h^{\dagger}$ & 8 & $-19584.27$ & 0.61\\
\noalign{\vskip 2pt}
F & $1s\,1s$ & 1 & $-41501.02$ & 0.03\\
 & $1s\,h$ & 3 & $-2210.83$ & 0.04\\
 & $t\,1s$ & 4 & $-2309.69$ & 0.04\\
 & $t\,h^{\dagger}$ & 12 & $-17832.44$ & 1.04\\
\noalign{\vskip 2pt}
Ne & $1s\,1s$ & 1 & $-41115.95$ & 0.03\\
 & $1s\,t$ & 8 & $-2247.70$ & 0.04\\
 & $t_i\,t_j$ & 12 & $-12157.43$ & 0.45\\
 & $t_i\,t_i$ & 4 & $-30378.76$ & 1.44\\
\end{tabular}\end{ruledtabular}
\end{table}
\section{Pair energies in open shells}
\label{app:rules}
In this appendix we test the four rules of Sec.~\ref{sec:pairs} on the open-shell atoms B through F, using the localized orbitals of Appendix~\ref{app:cbs}. We also show how much the sum of the pair energies depends on the choice of occupied orbitals.

In O, for example, we fit the $1s^2$ energy and the sum over the eight pairs formed from four up-spin $sp^3$ and two down-spin $sp$ hybrids. The target for the sum is eight times the mean in Table~\ref{tab:cbsos}. The core--valence pairs are not part of the fit. The errors that remain in their energies (Table~\ref{tab:rules}) enter $C$ with the opposite sign.

The fit we used for the total energies in Sec.~\ref{sec:atoms} differs from the four rules in two ways. It includes the core--valence pairs, and it does not average the weights over each shell. Following the four rules instead changes the $d_i$ by less than 1\% in every case of Table~\ref{tab:rules}, measured by the rms change divided by the original rms value. The resulting changes in the total energies, which we estimate to first order without repeating the many-electron calculations, are at most $2\,\uHa$.

\begin{table}[!tp]
\caption{\label{tab:cbsss}Parallel-spin pair energies in
$\uHa$ per pair. A single arrow gives the spin of both
electrons. For Be and Ne the multiplicity includes both
the up-up and down-down pairs.}
\footnotesize
\begin{ruledtabular}\begin{tabular}{lcccrr}
Atom & Spin & Pair & $m_\tau$ & $J_\tau^{\rm CBS}$ & $u_\tau$\\\hline
Li & $\uparrow$ & $1s\,2s$ & 1 & $-711.49$ & 0.01\\
\noalign{\vskip 2pt}
Be & $\mathrm{both}$ & $1s\,2s$ & 2 & $-867.15$ & 0.01\\
\noalign{\vskip 2pt}
B & $\downarrow$ & $1s\,2s$ & 1 & $-955.54$ & 0.01\\
 & $\uparrow$ & $1s\,h$ & 2 & $-1023.69$ & 0.01\\
 & $\uparrow$ & $h_i\,h_j$ & 1 & $-5484.19$ & 0.31\\
\noalign{\vskip 2pt}
C & $\downarrow$ & $1s\,2s$ & 1 & $-991.95$ & 0.01\\
 & $\uparrow$ & $1s\,h$ & 3 & $-1166.92$ & 0.02\\
 & $\uparrow$ & $h_i\,h_j$ & 3 & $-6178.48$ & 0.06\\
\noalign{\vskip 2pt}
N & $\downarrow$ & $1s\,2s$ & 1 & $-1009.45$ & 0.01\\
 & $\uparrow$ & $1s\,t$ & 4 & $-1259.83$ & 0.01\\
 & $\uparrow$ & $t_i\,t_j$ & 6 & $-6525.15$ & 0.01\\
\noalign{\vskip 2pt}
O & $\downarrow$ & $1s\,h$ & 2 & $-1185.37$ & 0.01\\
 & $\uparrow$ & $1s\,t$ & 4 & $-1318.01$ & 0.01\\
 & $\downarrow$ & $h_i\,h_j$ & 1 & $-6359.11$ & 0.28\\
 & $\uparrow$ & $t_i\,t_j^{\dagger}$ & 6 & $-6797.97$ & 0.01\\
\noalign{\vskip 2pt}
F & $\downarrow$ & $1s\,h$ & 3 & $-1297.22$ & 0.02\\
 & $\uparrow$ & $1s\,t$ & 4 & $-1348.41$ & 0.01\\
 & $\downarrow$ & $h_i\,h_j$ & 3 & $-7054.32$ & 0.03\\
 & $\uparrow$ & $t_i\,t_j^{\dagger}$ & 6 & $-7065.16$ & 0.01\\
\noalign{\vskip 2pt}
Ne & $\mathrm{both}$ & $1s\,t$ & 8 & $-1364.69$ & 0.01\\
 & $\mathrm{both}$ & $t_i\,t_j$ & 12 & $-7324.56$ & 0.02\\
\end{tabular}\end{ruledtabular}

\vspace{4pt}
\caption{\label{tab:cbssums}Contributions to the CBS IEPA
correlation energy in $\uHa$. We sum $m_\tau J_\tau^{\rm CBS}$
over opposite spins (OS), parallel spins (SS) and all
pairs using unrounded values. Adding the HF energy to
the total gives the IEPA energy.}
\footnotesize
\begin{ruledtabular}\begin{tabular}{lrrrr}
Atom & OS & SS & Total & $\sum_\tau m_\tau u_\tau$\\\hline
He & $-42044.38$ & --- & $-42044.38$ & ---\\
Li & $-44669.24$ & $-711.49$ & $-45380.73$ & 0.05\\
Be & $-93340.22$ & $-1734.30$ & $-95074.52$ & 0.25\\
B & $-126570.84$ & $-8487.13$ & $-135057.96$ & 3.30\\
C & $-144342.83$ & $-23028.16$ & $-167370.99$ & 1.88\\
N & $-148509.39$ & $-45199.64$ & $-193709.03$ & 2.25\\
O & $-212272.16$ & $-54789.72$ & $-267061.88$ & 5.61\\
F & $-271361.50$ & $-72839.25$ & $-344200.75$ & 13.07\\
Ne & $-326501.72$ & $-98812.21$ & $-425313.93$ & 11.88\\
\end{tabular}\end{ruledtabular}

\vspace{4pt}
\caption{\label{tab:rules}Correlation energy missing from the
opposite-spin core--valence pairs in $\uHa$. We give
$\sum_p(J_p-J_p^{\rm ref})$ and $\sum_p(J_p^W-J_p^{\rm ref})$
over these pairs, none of which enters the fit. We fit the
$1s^2$ energy and the sum over the $m_v$ opposite-spin valence pairs.}
\footnotesize
\begin{ruledtabular}
\begin{tabular}{lcrrrr}
 & & \multicolumn{2}{c}{12} & \multicolumn{2}{c}{12/24/12}\\
Atom & $m_v$ & Without $\hat W$ & With $\hat W$
             & Without $\hat W$ & With $\hat W$\\\hline
B & 2  & 186.4 &  14.0 &  74.9 &  5.5\\
C & 3  & 306.7 &  29.5 & 124.2 &  9.8\\
N & 4  & 442.3 &  44.0 & 179.9 & 15.0\\
O & 8  & 581.1 &  69.9 & 237.0 & 19.6\\
F & 12 & 728.5 & 100.1 & 298.0 & 25.8
\end{tabular}
\end{ruledtabular}
\end{table}

Even the pair sum depends on the orbitals. In N we replaced the four up-spin hybrids by a $2s$ and three $2p$ orbitals at fixed $\hat W$. This leaves the HF determinant and valence density unchanged, yet raises the valence pair sum by $1.3\,\mathrm{mHa}$ in the smallest basis and by $90\,\uHa$ more in 12/24/12. For the basis correction only this difference matters. Rotating the hybrids as a group relative to the grid changes the sum by only $0.2\,\uHa$ in 12/24/12.

\section{The error-function interaction}
\label{app:onsite}
In this appendix we obtain the estimate $b_i$ of Eq.~\eqref{eq:site-estimate}, including the constant $\kappa$, from the smooth interaction of Fig.~\ref{fig:smoothing}(a). Following Scemama and Savin\cite{ScemamaSavin2026Cusp} we model the local resolution of the basis by replacing $1/r$ with $\operatorname{erf}(\mu r)/r$. We match the value at $r=0$ to the on-site repulsion,
\begin{equation}
 \frac{2\mu_i}{\sqrt{\pi}}=V_{ii}.
 \label{eq:site-resolution}
\end{equation}
Thus $1/\mu_i$ depends only on the basis. In density-based
basis corrections it also depends on the state.\cite{Giner2018BasisCorrection}

For fixed $\mu$, consider the wavefunction obtained with the
smooth interaction, adjusting the one-electron potential to
keep the density unchanged. Its energy evaluated with the
Coulomb Hamiltonian is too high. For large $\mu$ the missing
correlation energy is\cite{GoriGiorgiSavin2006,FerteGinerToulouse2019}
\begin{subequations}
\begin{align}
 \overline E_{c,\mathrm{md}}^{\mathrm{sr},\mu}
 &=\frac{c_3}{\mu^3}\int n_2(\mathbf r,\mathbf r)\,d^3r
 +O(\mu^{-4}),\label{eq:asymptote}\\
 c_3&=\frac{2\sqrt\pi(1-\sqrt2)}{3}.
 \label{eq:asymptote-coefficient}
\end{align}
\end{subequations}
Here sr and md stand for short range and multideterminant.
The pair density $n_2$ of the Coulomb system counts each pair
twice. Thus the leading term is the expectation value of
$(2c_3/\mu^3)\delta^{(3)}(\mathbf r_1-\mathbf r_2)$ summed over pairs.

For the constant orbital in the cube of Sec.~\ref{sec:operator}
the matrix element of the delta function is
\begin{equation}
 \int |\varphi_i(\mathbf r)|^4\,d^3r
 =h^3(h^{-3/2})^4=\frac{1}{h^3}=\frac{1}{w_i^2}.
 \label{eq:cube-contact}
\end{equation}
For overlapping gausslets $1/w_i^2$ is a quadrature estimate
and can differ from $\int|\varphi_i|^4\,d^3r$. The double occupancy
carries two volume factors $w_i^2$, one per electron, whereas
the integral in Eq.~\eqref{eq:asymptote} carries only one.
Keeping only the on-site term and using Eq.~\eqref{eq:site-resolution}
gives
\begin{equation}
 b_i=\frac{2c_3}{w_i^2\mu_i^3}
    =\frac{32(1-\sqrt{2})}{3\pi w_i^2 V_{ii}^3}.
 \label{eq:match}
\end{equation}
For the cube, averaging $1/r_{12}$ gives $V_{ii}=1.88/h$, so that $b_i=-0.21\,\Ha$ whatever the size of the cube. On a cubic lattice of G10 gausslets of spacing $h$ we again have $w_i^2=h^3$, but the integral diagonal approximation gives $V_{ii}=2.41/h$ and thus $b_i=-0.10\,\Ha$.

\interlinepenalty=10000
\bibliography{ref}
\end{document}